\documentclass[aip,jcp,reprint,unsort,twocolumn,longbibliography]{revtex4-2}
\usepackage{graphicx}
\usepackage{amsmath,amssymb}
\usepackage{dcolumn}% Align table columns on decimal point
\usepackage{bm}% bold math
\usepackage{color}% color text
\usepackage{mathtools}

\renewcommand{\vec}[1]{\mathbf{#1}}

\newif\ifgraph
\graphtrue             %
\begin{document}
\title{Brownian motion of an elliptical active particle in a narrow channel}

\author{Shubhadip Nayak, Poulami Bag and Pulak K. Ghosh$^*$\footnote{E-mail: pulak.chem@presiuniv.ac.in (corresponding author)}}

 \affiliation{ Department of Chemistry,
Presidency University, Kolkata 700073, India\\
$^*$Email: pulak.chem@presiuniv.ac.in (corresponding author)}

\date{\today}

\begin{abstract}
We study Brownian diffusion of elliptical particles in a narrow and structureless two-dimensional channel filled with a highly viscous fluid. Both the cases of active and passive particles are investigated, considering different orientations of the self-propulsion direction relative to the particle’s body frame.
 We derive expressions for the stationary spatial and orientational distributions of elliptical disks under restricted rotational motion in the channel. Our study shows that, owing to configurational degeneracy (entropy), particles are most likely to remain at the center of the channel as long as the self-propulsion speed is weaker than the characteristic thermal velocity. In contrast, at sufficiently strong self-propulsion, particles prefer to remain near the walls.
 This wall accumulation leads to a drastic rise in diffusivity as the channel width increases just beyond the particle's major axis. Under these conditions, an active prolate particle (self-propulsion velocity aligned with the major axis) diffuses orders of magnitude faster than in free-space scenarios. Such a conspicuous excess diffusion is a distinctive feature of non-spherical active particles. 
In this regime, although the particle can rotate fully, confinement strongly influences its dynamics; we adopt a two-state Markov model to characterize unbiased transport of active particles.
Further, our results establish that prolate active swimmers diffuse faster and are much more motile in the channel than the other configurations considered. These findings are potentially important for understanding the drift and diffusion of natural or artificial active swimmers, such as bacteria, viruses, self-propelled Janus particles, etc., where species are non-spherical and diffuse through narrow, confined structures.

\end{abstract}
\maketitle
\section{Introduction}
\begin{figure}[tp]
\centering \includegraphics[width=8cm]{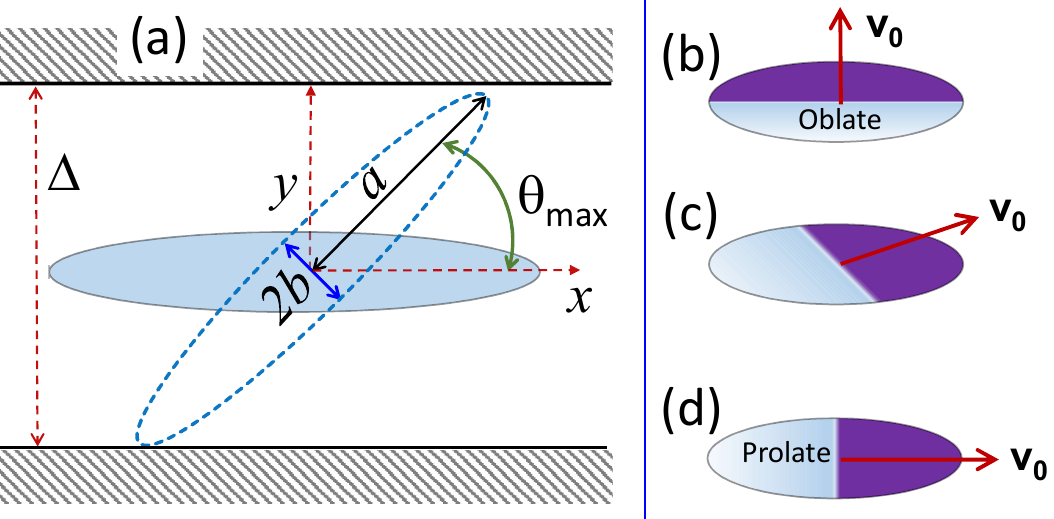}
%\centering \includegraphics[width=8cm]{Fig1cde.pdf}
\caption{ (Color online)
The left panel (a) depicts a schematic of an elliptical particle confined within a narrow channel of width \(\Delta\). The particle has major and minor axis lengths \(2a\) and \(2b\), respectively. When \(2b < \Delta < 2a\), the particle can rotate up to a maximum angle \(\theta_{\text{max}}\). The right panel shows schematics of active Janus particles, illustrating three distinct orientations of self-propulsion with respect to the particle’s body frame: (b) Oblate -- self-propulsion velocity \(\vec{v_0}\) along the minor axis, \(\phi = \pi/2\); (c) intermediate situation, \(\phi = \pi/4\); (d) Prolate -- self-propulsion acting along the major axis, \(\phi = 0\).
 \label{F1}}
\end{figure}

%Diffusion of micro- and nanometer-sized particles in confined structures plays a pivotal role in transport control and triggers functionalities in living systems as well as emerging nano-devices. Examples include intercellular transport of nutrients and key molecules without expending cellular energy; dialyzers used in hemodialysis for medical applications; operating fuel cells that mimic natural photosynthesis; lab-on-a-chip technologies; and controlled doses of medicine through smart adhesive medical stickers, such as transdermal patches. In all these situations, diffusion occurs under geometric constraints, and particles are non-spherical.  

Diffusion of micro- and nanometer-sized particles in confined structures plays a pivotal role in transport control and triggers functionalities in living systems as well as emerging nano-devices~\cite{Bio1,Bio2,Bio3,Hangi-rev2,holcman-review,bacteria-diff,jcp1,Schimansky-Geier-1,Burada1}. Examples include intercellular transport of nutrients and key molecules without expending cellular energy~\cite{Bio1,Bio2,Bio3}; dialyzers used in hemodialysis for medical applications \cite{Hemodialysis1,Hemodialysis2,Hemodialysis3}; controlled doses of medicine through smart adhesive medical stickers, such as transdermal patches~\cite{drag-1,drag-2}; operating fuel cells that mimic natural photosynthesis~\cite{photo-system1}; and lab-on-a-chip technologies~\cite{lab-on-a-chip-1}. In all these situations, diffusion occurs under geometric constraints, and particles are mostly non-spherical.

Fluctuation statistics govern diffusion in bulk fluid; in confined spaces, particle-wall interactions, particle shape and size, and the structure of confinement determine particle trajectories. The boundary effects alter spatial hydrodynamic mobility and, to a large extent, the availability of configurational space. Thus, diffusion becomes anisotropic and strongly space-dependent. Because of practical relevance and huge application potential, over the last few decades, a lot of research work has focused on Brownian diffusion under constraints~\cite{Jacobs1,Zwanzig,Reguera1,Kalinay2,Kalinay1,Bao-1,Bao-2,JPCC-zeolites,Kullman,JPCC-oxygen-diff,ourSR1,ourSR2,HangSR,DSR1,DSR2,Schimansky-Geier-3,inertia-our,Schimansky-Geier-2}. The important theoretical developments on diffusion in confined geometry are based on the so-called Fick-Jacobs approximation~\cite{Jacobs1,Zwanzig,Reguera1,Kalinay2,Kalinay1,HangSR,DSR1,DSR2,Reguera2,Reguera3}. It simplifies the transport problem in 2D or 3D narrow channels with smoothly varying cross-sections by mapping onto an easy-to-solve effective one-dimensional equation. This approximation relies on the assumption that particles rapidly equilibrate along the perpendicular direction of the channel axis. Alternative theoretical approaches based on the random walker models are also relevant~\cite{Singer-1,Singer-2,Singer-3,Singer-4,Singer-5,Dagdug1,Berezhkovskii1,Berezhkovskii2}. Previous works based on both approaches produce interesting results on diffusion, drift, first-passage-time statistics, and non-equilibrium phenomena in confined structures. However, these theoretical approaches fail to address the diffusion of active particles in confined geometries, where unusual particle-wall interaction change scenarios~\cite{circular-cavity,jcp1,JP1,JP2,Bao-3,Puglisi1, Olsen1,Caprini,hydro-dynamics-1,Caprini1}. Most of the useful progress in this direction is based on numerical simulations supported by analytical reasoning.

Apart from a few works, most of the earlier studies in this direction predominantly focused on point-sized or spherical particles, assuming that their rotational dynamics remain unaffected due to interaction with boundary walls. In contrast, non-spherical particles display distinct features, as both their rotational and translational motion get affected by boundary effects, resulting in significantly richer dynamics. Perrin's~\cite{Perrin} classical hydrodynamic treatment for an elliptical particle shows that translational mobilities vary along the major and minor axes. In confined environments, this intrinsic anisotropy arising from particle shape gets further amplified due to the restricted rotational dynamics.

A particle's shape and orientation facilitate its transport, accumulation, and alignment within confinement structures in a controlled manner~\cite{Han1,ANM-1,ANM-2,Liebchen1,Zheng1,Li1,Li2,our-elliptical-1,Norris}. In numerous technological and medical applications, anisotropic active particles offer several advantages over their spherical peers. For instance, elliptical self-propelled Janus-type particles serve as a better model of drug carriers; their orientation-dependent drift and diffusion enable them to navigate easily through narrow biological passages.

Given its vast application potential, we investigate the diffusion of an elliptical particle in a structureless narrow channel. We consider the cases of both passive and active particles, with various self-propulsion directions with respect to the particle's body frame [see Fig. 1(b-d)]. We emphasize the following situations: (i) The particle's major axis is larger than the channel width --- here, the particle rotation is restricted within a certain range, $-\theta_c \leq \theta \leq \theta_c$, depending on its distance from the center of the particle. For a given position of the particle's center, we derive an expression for the particle's orientation distribution $p(\theta,t)$ using Neumann boundary conditions applied at both ends ($\theta = \pm \theta_c$). We then extend our calculation to the equilibrium distribution of the particle's orientation and centre, and rotational relaxation dynamics. Further, we examine the diffusion of the particle with and without self-propulsion. (ii) When the channel width is a little larger than the largest diameter of the particle, the rotational relaxation processes of an active prolate become much slower than in free space. Particles exhibit a prolonged diffusion transient with a giant diffusivity. Such a discernible effect is restricted to only active prolates.

Note that our study considers diffusion in a highly damped situation where the effect of inertia can safely be ignored. We further ignore inter-particle interaction; this corresponds to a very dilute solution of active particles in a channel. Thus, no collective motion and unusual phase behaviour like motility-induced phase separation~\cite{mips-1,mips-2,mips-3,mips-4,mips-5,mips-6,mips-7} are beyond the scope of our study.

We organize this paper as follows: In Sec. II, we introduce our model that describes the dynamics of an elliptical active particle diffusing in a channel.  We discuss the significance of the relevant parameters associated with self-propulsion, the particle's anisotropy, and confinement.
 Section IIIA  briefly reviews free-space diffusion of an elliptical active particle. Rotational Brownian motion, with and without a fixed particle-wall distance, is examined in Sec. IIIB. The impact of self-propulsion on the stationary distribution has been explored in Sec. IIIC. We examine rotational relaxation and the autocorrelation function in Sec. IIID. In Sec. IIIE, we demonstrate translational diffusion for particle's largest diameter is larger than the channel cross-section. Finally, we present a two-state Markov model to interpret diffusion of active particles when the channel width is a bit larger than the particle's major axis. We summarize our findings with concluding remarks in Sec. IV.

\section{Model}\label{Model}
We consider an elliptical self-propelled particle with the largest diameter \(2a\) and the smallest diameter \(2b\), which is diffusing within a two-dimensional straight channel of cross-section \(\Delta\) [as shown in Fig. 1(a)]. The non-spherical geometry affects the particle's movement, resulting in direction-dependent friction parameterized by two distinct drag coefficients: \( \gamma_a \) and \( \gamma_b \). These coefficients describe the hydrodynamic friction for the particle's movement parallel to its major and minor axes, respectively. It is obvious that \( \gamma_a < \gamma_b \). Defined in the body frame, for a passive particle, the principal diffusion constants (along the major and minor axes) are expressed as \( D_a = {k_B T}/{\gamma_a} \) and \( D_b = {k_B T}/{\gamma_b} \), where \( k_B \) is the Boltzmann constant and \( T \) denotes the absolute temperature.
   
In the absence of geometric constraints that restrict the particles' rotational and translational motion, the dynamics of an elliptical particle's center of mass and orientation can be described by the following set of coupled stochastic differential equations~\cite{Han,Hu1,Lowen-1},
\begin{eqnarray}
\dot{x} &=& v_0\cos(\theta+\phi) +\xi_x(t),\label{Langevin1}\\
\dot{y} &=& v_0 \sin(\theta+\phi)+\xi_y(t), \label{Langevin2}\\
\dot{\theta} &=& \xi_\theta(t). \label{Langevin3}
\end{eqnarray}
Here, \(\{x, y\}\) is the instantaneous position of the particle's center of mass, and \(\theta\) denotes the orientation of the major axis relative to the positive x-axis. Note that the equations above assume an overdamped limit, where inertia does not affect the particle's dynamics. The translational noises, \(\xi_x(t)\) and \(\xi_y(t)\), are modeled by statistically independent Gaussian white noises with the following moments,
\begin{eqnarray}
\langle \xi_i(t) \rangle = \langle \xi_j(t) \rangle = 0, \;
\langle\xi_{i}(t)\xi_{j} (t') \rangle=2D_{ij} \delta(t-t'), \label{tran}
\end{eqnarray}
where $i=x,y$. The diffusion tensor $D_{ij}$, which couples the translational motion with rotational diffusion, is given by~\cite{Han,Hu1,Broeker2024,Kurzthaler2016},
\begin{eqnarray}\label{diff-tensor}
D_{ij}=D_{+}\delta_{ij}+D_{-}M_{ij}(\theta)
\end{eqnarray} 
with, 
\[
   M=
  \left[ {\begin{array}{cc}
   \cos(2\theta) & \sin(2\theta) \\
   \sin(2\theta) & -\cos(2\theta) \\
  \end{array} } \right]
,\]
and, \(D_{+} = ({D_{a} + D_{b}})/{2}\) and \(D_{-} = ({D_{a} - D_{b}})/{2}\).

The self-propulsion velocity $\vec{v_0}$, with modulus \(v_0\), is oriented at an angle \(\phi\) with respect to the particle’s major axis [see Fig. 1(b-d)]. Consequently, its components along the channel axis (taken as the positive \(x\)-direction) and the transverse direction are given by $\{v_x, v_y\} = \{v_0\cos(\theta+\phi),v_0\sin(\theta+\phi)\}$.   The particle's (as well as $\vec{v_0}$) orientation evolves in time according to the equation (\ref{Langevin3}). The rotational thermal fluctuations $\xi_\theta(t)$  follows similar  statistical properties like the translational noises,   
\begin{eqnarray}
\langle \xi_\theta(t) \rangle = 0, \; && \;  \langle \xi_{\theta}(t)\xi_{\theta} (t') \rangle=2D_{\theta}\delta(t-t'). \label{rot}
\end{eqnarray}
Orientational behavior, which plays a key role in dictating the particle's overall motion, is characterized by the rotational diffusion constant, \( D_\theta \). It quantifies how quickly the particle's orientation changes over time. The corresponding rotational relaxation time and persistent length, in free space, are defined by the equation \( \tau_\theta = {1}/{D_\theta} \) and $l_\theta = v_0/D_\theta$, respectively.  Further, in free space, the autocorrelation function of the components of self-propulsion is given by, 
\begin{eqnarray}
\langle v_x(t)v_x(0) \rangle = \langle v_y(t)v_y(0) \rangle= \frac{1}{2}  v_0^2 e^{-D_\theta|t|}. \label{v-auto-corr}
\end{eqnarray}
%Our study consider an elliptical disk confined between two parallel walls with separating distance comparable to the particle size. When, particle's major axis is larger than the channel width a considerable impact is expected in particle's diffusion. We consider wall's are perfectly reflecting. Although our study mainly based on the analytical calculations, our results are fully supported by simulation data obtained by direct numerical integration of Langevin equations (\ref{Langevin1}-\ref{Langevin2})    taken into account appropriate boundary condition. Simulation details is presented in the Sec.~xxxx.
 
Our study focuses on the dynamics of an elliptical disk confined between two parallel walls, with a separation distance comparable to the particle's size. So that all, the entire relaxation process as well as long-time diffusion behaviour is governed by boundary effects. When the particle's major axis is larger than the channel width, a significant impact on the particle's diffusion is expected. We consider the walls to be perfectly reflecting. Although our study is primarily based on analytical calculations, our results are fully supported by simulation data obtained through the direct numerical integration of Langevin equations (\ref{Langevin1}-\ref{Langevin3}), taking appropriate boundary conditions into account. Further, in some cases, our analysis rests on the numerical simulations where finding an analytic expression is a formidable task.   %Details of the simulations are presented in Section ~xxxx.

\section{Results and discussion}
We begin with a concise overview of the diffusion behavior of an active elliptical particle in an unconfined environment. This foundational understanding will serve as a benchmark for evaluating the effects of confinement on such non-spherical particles. Prior research works~\cite{Han,Anirban-1} have thoroughly explored the diffusion dynamics of both passive and active elliptical disks in two dimensions, but neglecting geometric constraints.  However, these earlier investigations offer analytical results that have laid the groundwork for further investigations into how varying spatial constraints can alter the diffusion characteristics of these active particles.  
\subsection{Diffusion in free space}
The anisotropic shape of an ellipsoidal particle makes translational and rotational motion coupled. For observation times much shorter than rotational relaxation, translational diffusion of a passive particle along its major and minor axes can safely be treated as independent, which allows one to define distinct diffusion constants \( D_a \) and \( D_b \) for analysis. However, in the long time limit, \( \tau_\theta \); \( t \gg \tau_\theta \), a different diffusion behavior becomes apparent. The particle exhibits isotropic diffusion with a new effective diffusion constant, \( D = (D_a + D_b)/2 \). Notably, for a quite long observation time window, in between the transient anisotropic and isotropic diffusion regimes, the particle exhibits non-Gaussian normal diffusion~\cite{Han,NGND5,mips-7}.

When a self-propelled elliptical particle is oriented at an angle \(\theta_0\) at \(t=0\) in free space, its mean and mean-square displacement are given by,
\begin{eqnarray}\label{x-mean}
\langle \Delta x \rangle = \frac{v_0\cos(\theta_0+\phi)}{D_\theta}\left[1 - \exp\left(-D_\theta t\right)\right] 
\end{eqnarray}
and,
\begin{eqnarray}\label{x-msd-1}
\langle \Delta x^2 \rangle &=& 2D_{+} t + \frac{D_{-} \cos 2\theta_0}{2D_\theta} \left[1 - \exp\left(-4D_\theta t\right)\right] 
\nonumber \\
&+&
\frac{v_0^2 \cos[2(\theta_0+\phi)]}{12D_\theta^2}\left( 3-4e^{-D_\theta t} + e^{-4D_\theta t}\right) 
\nonumber \\
&+& \frac{v_0^2}{D_\theta^2}\left(D_\theta t + e^{-D_\theta t} -1 \right) 
\end{eqnarray}
In the absence of geometric constraints on the rotational and translational motion of the elliptical particle, in the short-time limit (\( t \ll 1/D_\theta \), linear regime), the moments of $\Delta x$ are given by,
\begin{subequations}
%\begin{eqnarray}
\begin{align}
\langle \Delta x \rangle &= v_0 \cos (\theta_0+\phi) t \label{x-mean-short-linear}\\
\langle \Delta x^2 \rangle &= 2(D_{+} + D_{-}\cos 2\theta_0 )t. \label{x-msd-short-linear}
\end{align}
%\end{eqnarray}
\end{subequations}
It is apparent that, in the short-time limit, although $\langle \Delta x \rangle$ depends on the direction of the particle's self-propulsion velocity relative to the body frame and on the particle's initial orientation, the mean-square displacement is independent of self-propulsion. In the intermediate time window, quadratic terms dominate.  This region becomes most evident when the self-propulsion contribution is much larger than normal Brownian thermal diffusion,   
\begin{eqnarray}\label{x-msd-short}
 \langle \Delta x^2 \rangle \approx \frac{v_0^2}{2}\left(1+\cos[2(\theta_0+\phi)]\right)t^2.
\end{eqnarray}
Comparing the expression for \(\langle \Delta x \rangle\) in Eq.~(\ref{x-mean-short-linear}), we note that --- consistent with our expectations for the ballistic regime --- the mean-square displacement satisfies, \(\langle \Delta x^2 \rangle = \langle \Delta x \rangle^2\) and is insensitive to rotational dynamics.

On the other hand, in the long time limit, \( t \gg 1/D_\theta \), the expression (\ref{x-msd-1}) simplifies to,
\begin{eqnarray}\label{x-msd-long}
\langle \Delta x^2 \rangle = 2\left(D_{+}+\frac{v_0^2}{2D_\theta}\right)t,\; {\rm and} \; \langle \Delta x \rangle = \frac{v_0\cos(\theta_0+\phi)}{D_\theta}. \nonumber \\
\end{eqnarray} 
Interestingly, in the long time diffusion of an active elliptical particle is insensitive to the orientation of the self-propulsion velocity with respect to the particle's body frame. 
 
%\begin{figure}[tp]
%\centering \includegraphics[width=8cm]{Fig2a.pdf}
%\centering \includegraphics[width=8cm]{Fig2b.pdf}
%\centering \includegraphics[width=8cm]{Fig1cde.pdf}
%\caption{ (Color online) (a)  Mean exit time $\tau_{ex}$ as a function of rotational diffusion constant, $D_\theta$ for different shape of the particles (see legends). Inset depicts position and direction of the particle at $t = 0$. (b) $\tau_{ex}$ versus $D_\theta$ for different size of the opening sizes and $a/b= 4$. Here the initial condition is the same intial condition as the upper pannel. In the both panels, the dotted and dashed lines are guide to the eye depicting power growth of the form  $\tau_{ex} = B \sqrt{D_\theta}$ (see text). Other parameters (unless reported otherise in the legends) are: $D_a=0.2$, $D_b = D_a(b/a) \;\; {\rm and } \; \;  y_L = 4, \; b = 0.09. $  \label{F2} }
%\end{figure}

\subsection{Rotational Brownain motion in a narrow channel} \label{rotational}
The probabilistic Fokker-Planck description for rotational diffusion corresponding to the Langevin equation~(\ref{Langevin3})  is given by,
\begin{eqnarray}\label{R-diffusion-eqn}
\frac{\partial p(\theta,t)}{\partial t} = D_\theta \frac{\partial^2 p(\theta,t)}{\partial \theta^2},
\end{eqnarray}
where $p(\theta,t)\; d\theta$ is the probability of finding the elliptical particle with its major axis oriented between $\theta$ and $\theta+d\theta$ at time $t$. Recall that \( D_\theta  \) is the rotational diffusion coefficient.

When a particle is placed in a 2D straight channel with a width $\Delta$ narrower than the particle's largest diameter($2a$), the particle's rotational motion becomes restricted. If the particles centre is at a distance $d$ from the nearest wall [see Fig.1(a)], the maximum tilting angle $\theta_c$ is given by, 
\begin{eqnarray}\label{theta-c}
\theta_{\text{c}}(y) = \arcsin\left( \sqrt{ \frac{d(y)^2 - b^2}{a^2 - b^2} } \right).
\end{eqnarray}
 Here, parameters are defined by the constraints  $b \leq d < a$. We set $y=0$ straight down the middle of the channel; thus, $d(y)=\Delta/2-|y|$. For a given channel width, and $\Delta < 2a$, the maximum tilting angle, $\theta_c(0)=\theta_{max} = \arcsin( \sqrt{ {[\Delta^2/4 - b^2}]/[{a^2 - b^2}]})$. To advance our analysis, we require the solution of Eq.~(\ref{R-diffusion-eqn}) under the condition of restricted rotation. It is important to note that the distance \( d \) varies over time due to translational diffusion of the particle's center of mass. As a result, the tilting angle becomes time-dependent.  To bypass the complexities introduced by this time-dependent behavior, we first focus on the aspect of rotational diffusion while assuming the position of the particle's center remains fixed. This simplification allows for a more straightforward analysis. Next, we derive the stationary distribution of orientations by averaging over particle positions across the channel cross-section. This approach will help illustrate the influence of translational diffusion on the stationary orientational distribution of the particles within their confined environment.

%Here, $b \leq d \leq a$. To proceed further we need solution of Eq.~(\ref{R-diffusion-eqn}) with restricted rotation. Note that the distance, $d$ of the particle from the channel walls evolves in time due to transnational diffusion of the particle's centre of the mass. Thus, the tilting angle the $\theta_c$ becomes time dependent. To simplify the problem, we first consider rotational diffusion for a fixed position of the particle's centre. Then, we obtain stationary distribution of orientations by taking averaging over the particle distribution over the channel cross-section.
       
\subsubsection{Orientation Distribution For a Fixed Particle-Wall Distance}
For a fixed position of the particle's center of mass, it is restricted to rotate within the range \( \theta \in \left[ -\theta_c, +\theta_c \right] \). We first assume that \( v_0 = 0 \) (i.e., a passive particle) and that there are no interactions between the wall and the particle except for elastic collisions. This scenario is equivalent to Brownian motion between two reflecting walls, with Neumann boundary conditions applied at both ends,  
\begin{eqnarray}\label{boundary_cond1}
\left. \frac{\partial p}{\partial \theta} \right|_{\theta=-\theta_c} = \left. \frac{\partial p}{\partial \theta} \right|_{\theta=\theta_c} = 0.
\end{eqnarray}
With these no-flux boundary conditions, the general solution can be expressed in the form of the following  Fourier cosine series, 
\begin{eqnarray}\label{dis2}
p(\theta,t) &=& a_0 + \sum_{n=1}^{\infty} a_n \cos\left( \frac{n \pi \theta}{\theta_c} \right) e^{-D_\theta \left( \frac{n \pi}{\theta_c} \right)^2 t}\nonumber \\
&+& \sum_{\substack{m=1\\m\ {\rm odd}}}^{\infty}  
b_m\sin\left(
\frac{m\pi\theta}{2\theta_c}
\right)
e^
{-D_\theta \left(\frac{m\pi}{2\theta_c}\right)^2 t}.
\end{eqnarray}
Note that one can arrive at the same solution using the method of images, based on reflection and superposition of the free-diffusion propagator~\cite{Crank1975}.

In the long time limit, \( t \to \infty \), the distribution function is \( p(\theta,t) \to a_0 \).
This constant value \( p(\theta,\infty) \) implies that diffusion homogenizes the distribution function over time. Note that $a_0$ is average over initial distribution. Where the coefficients \( a_n \) are determined by the initial condition \( p(\theta,0) \),
\begin{eqnarray}
a_0 &=& \frac{1}{2\theta_c} \int_{-\theta_c}^{+\theta_c} p(\theta,0) \, d\theta, \nonumber\\
a_n &=& \frac{1}{\theta_c} \int_{-\theta_c}^{+\theta_c} p(\theta,0) \cos\left( \frac{n \pi \theta}{\theta_c} \right) d\theta, \quad n \geq 1.\\
b_m &=& \frac{1}{\theta_c} \int_{-\theta_c}^{+\theta_c} p(\theta,0) \sin\left(\frac{m \pi \theta}{2\theta_c} \right) d\theta \label{odd-eg-1}
\end{eqnarray}
 Lets consider at $t=0$, particle is injected with an angle $\theta=0$, i.e., $p(\theta,0)=\delta(\theta)$. This produces, $ a_0 = 1/2\theta_c$, $a_n = 1/\theta_c$, and $b_m = 0$. By substituting these values into Eq.(\ref{dis2}), we get,
\begin{eqnarray}\label{dis-final-free-theta}
p(\theta,t)  = \frac{1}{2\theta_c} + \frac{1}{\theta_c} \sum_{n=1}^{\infty} \cos\left( \frac{n \pi \theta}{\theta_c} \right) e^{-D_\theta \left( \frac{n \pi}{\theta_c} \right)^2 t}
\end{eqnarray}
\begin{figure}[tp]
\centering \includegraphics[width=8cm]{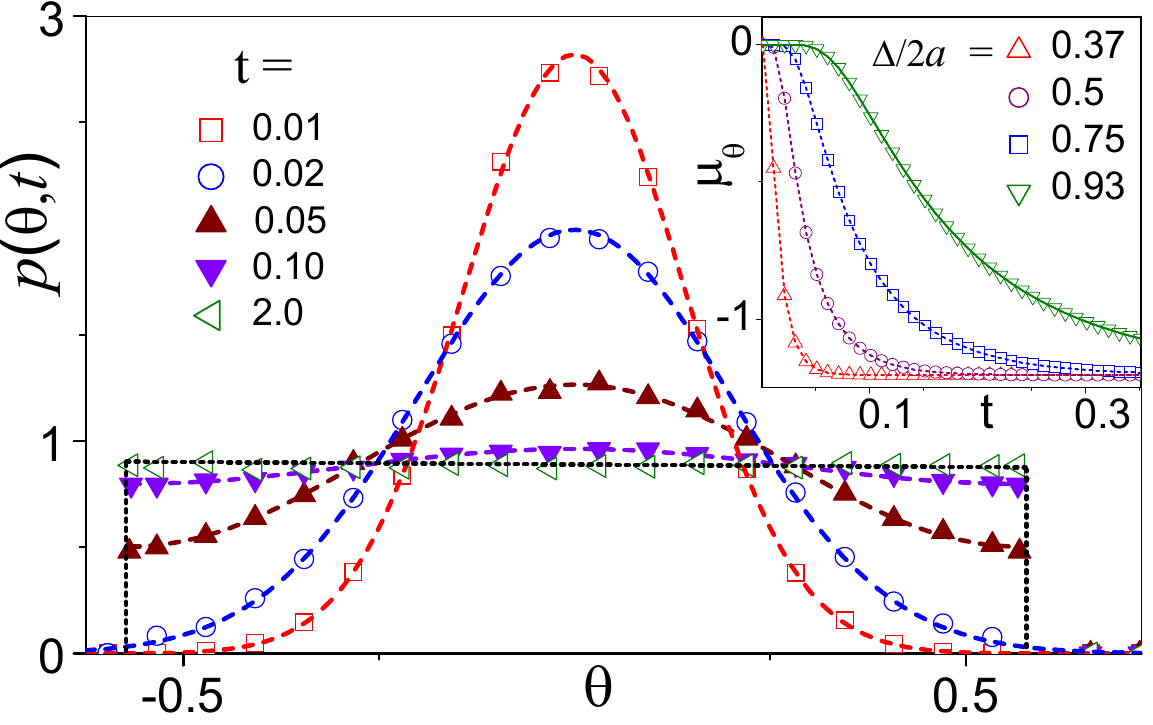}
%\centering \includegraphics[width=8cm]{Fig1cde.pdf}
\caption{ (Color online)
Probability density function $p(\theta,t)$ at different times (see legends) and fixed particle wall distance ($y=0$). Inset plots excess kurtosis $\mu_\theta(t)$ as a function of time for different channel widths (see legends). At $t=0$, the elliptical particle is placed at the channel centre with $\theta=0$. Symbols are numerical results and dotted lines are predictions based on Eq.~(\ref{dis-final-free-theta}). The simulation parameters (unless otherwise specified in the legends): $\Delta=0.6, \; a=0.54, \; b = 0.09,\; v_0 = 0,\; D_{\theta} = 1$ and $D_a = D_b = 0$.  \label{F1}}
\end{figure}
Note that due to the symmetric initial condition, the integral in Eq.~(\ref{odd-eg-1}) vanishes. Thus, the orientation distribution function contains only even eigenmodes. Figure 2 depicts the variation of \( p(\theta,t) \) as a function of \( \theta \) for different \( t \). At \( t \to 0 \), the distribution \( p(\theta,t) \) is Gaussian with variance \( 2D_\theta t \). With the elapsing time, the distribution gradually deviates from Gaussianity. The excess kurtosis, \( \mu_\theta(t) = \langle \theta^4 \rangle/\langle \theta^2 \rangle^2 - 3 \), depicted in the inset of Fig.~2, rapidly grows negative in time. In the long-time limit, \( p(\theta,t) \) reaches the uniform equilibrium distribution for a fixed \( \theta_c \):
 \begin{eqnarray}\label{p_theta_c-fixed-st}
p_{\text{eq}}(\theta,\theta_c) = {1}/{2\theta_c}, \quad \theta \in [-\theta_c, \theta_c]
\end{eqnarray}
and the excess kurtosis converges to its asymptotic value, \( \mu_\theta(\infty) = -\frac{6}{5} \). This longtime behavior is independent of the initial condition.

 %To measure the deviation from the Gaussian distribution, we estimate the first few moments that could be useful to calculate the displacement of the particle's center in some limiting situations.
%To quantify this deviation from the Gaussian distribution, we derive expressions for the first few moments of the distribution. These statistical moments are instrumental for evaluating the displacement of the particle’s center in a variety of limiting scenarios. % thereby providing insights into the underlying physics of particle diffusion in the system under consideration.

\subsubsection{Equilibrium Spatial Distribution of the Center of an Elliptical Passive Particle in a Channel}  
Consider a passive elliptical particle initially placed at the center of the tube (\( y = 0 \)) with an orientation \( \theta = 0 \). As time advances, both the particle’s center of mass and its orientation undergo diffusion. The particle’s center becomes distributed within the region \( |y| \leq ({\Delta}/{2} - b) \), where the particle's semi-minor axis $b$ is an effective excluded distance from the walls. Let \( \rho(y,t) \) be the probability density function for the particle’s \( y \)-coordinate at time \( t \). In the short-time limit --- before the particle “feels” the presence of the walls—the distribution is approximately Gaussian, 
\begin{eqnarray}\label{rhoyt}
\rho(y,t) \approx \frac{1}{\sqrt{4\pi D_b t}} \exp\!\left(-\frac{y^2}{4 D_b t}\right).
\end{eqnarray}
Recall that \( D_b \) is the translational diffusion coefficient in the \( y \)-direction when the particle's orientation is parallel to the channel axis. For a spherical particle, one might expect a uniform stationary distribution in the long-time limit across the allowed region \( |y| \leq \frac{\Delta}{2} - b \). However, this is not the case for an elliptical particle. The steady-state probability of finding the particle at a given transverse position \( y \) depends on the range of accessible orientations \( \theta \) at that location. Near the walls, geometric constraints restrict the possible orientations, reducing the local configurational degeneracy (or entropy). Consequently, the equilibrium distribution \( \rho_{\text{eq}}(y) \) is non-uniform and weighted by the orientational freedom available at each \( y \). Furthermore, the configurational entropy at a given position is related to the maximum tilting angle, as defined in Eq.~(\ref{theta-c}).  Thus,  
\begin{eqnarray}\label{py}
\rho_{\text{eq}}(y) = N_y \theta_c(y),
\end{eqnarray}
where, $N_y$ is the normalization constant.
\begin{figure}[tp]
\centering \includegraphics[width=8cm]{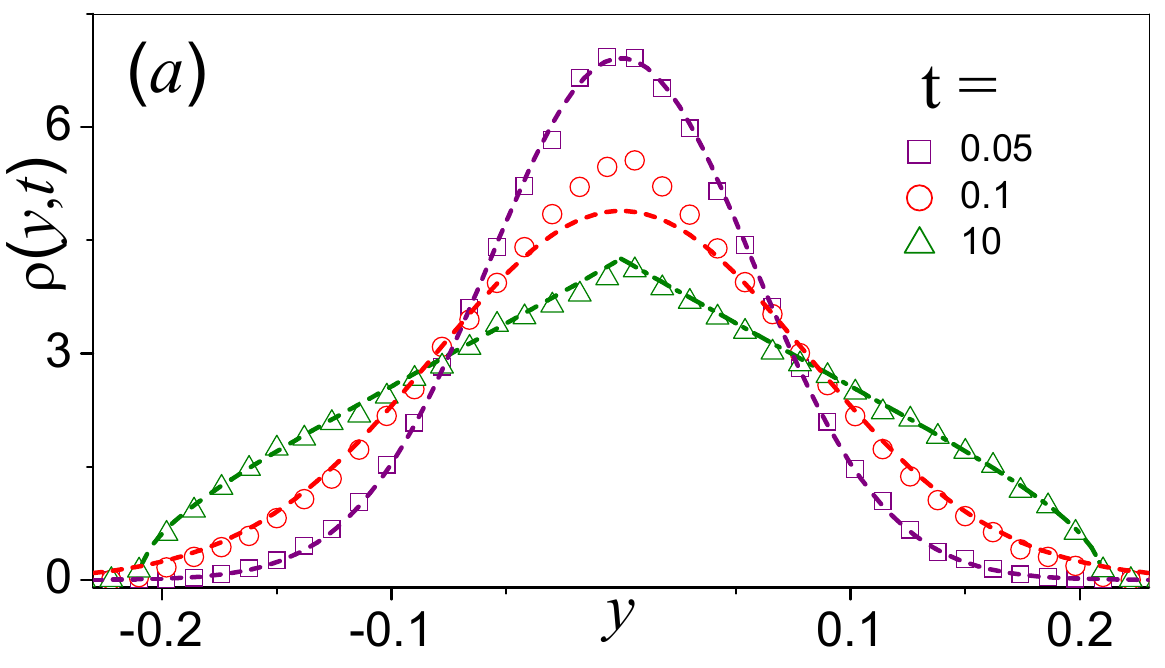}
\centering \includegraphics[width=8cm]{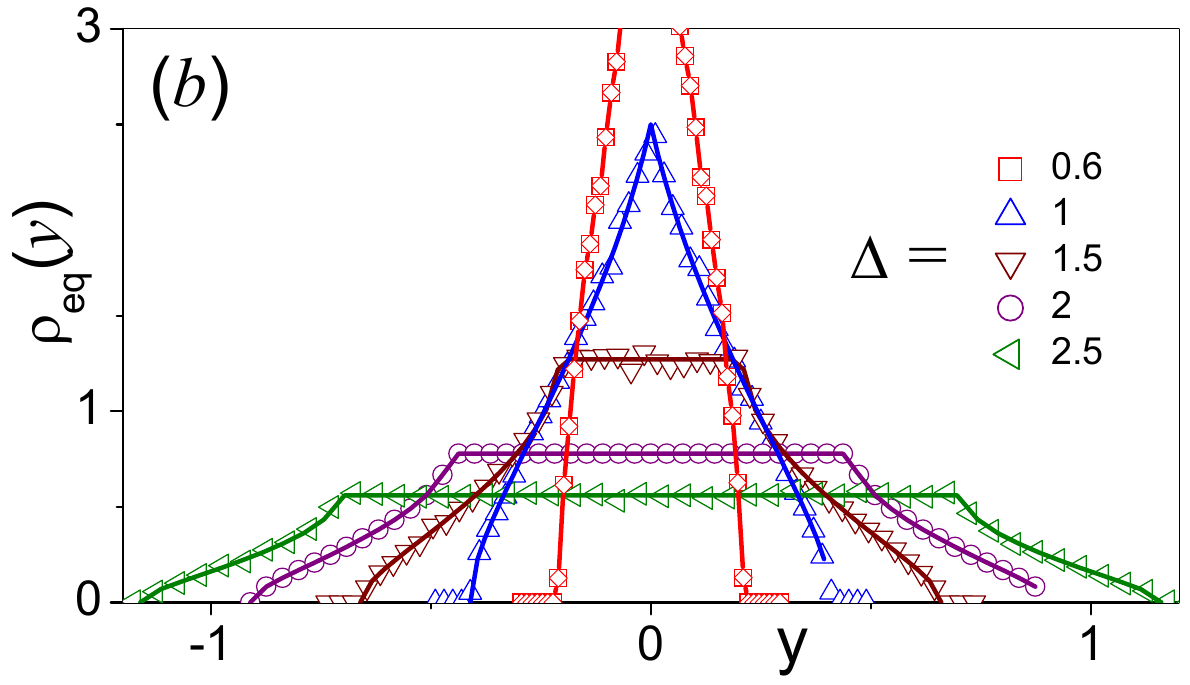}
%\centering \includegraphics[width=8cm]{Fig1cde.pdf}
\caption{ (Color online)
(a) Probability density function $\rho(y,t)$ of the particle centre across the channel width at different times (see legends).  At $t=0$, the elliptical particle is placed at the centre of the channel with $\theta=0$.  The dotted lines and dashed lines are the analytical estimates in the limit $t\to 0$ [given by Eq.~(\ref{rhoyt})] and $t\to \infty$ [given by Eq.~(\ref{py})], respectively. (b) Stationary probability density function $\rho_{eq}(y)$ of the particle centre across the channel width at different channel cross-sections (see legends). Symbols are numerical results, while the solid lines are estimations based on Eq.~(\ref{py-gen}).  The simulation parameters (unless otherwise specified in the legends): $\Delta=0.6, \; a=0.54, \; b = 0.09,\; v_0 = 0, \; D_{\theta} = 1$ and $D_a =0.2, D_b = (b/a)D_a$.  \label{F1}}
\end{figure}
The equilibrium distribution function $\rho_{\text{eq}}(y)$ depicted in Fig.~3(a) indicates that the probability of finding the particle is highest at the center of the channel and decreases toward the walls, where the particle is least likely to be located. These trends are completely in accordance with simulation results obtained by direct numerical integration of Langevin equations [see Fig.~3(a)]. The stationary distribution function~(\ref{py}) can be generalized for the channel with width larger than the particle's major axis,
\begin{eqnarray}\label{py-gen}
\rho_{\text{eq}}(y) = \tilde{N}_y  \left[\theta_c(y) \Theta(a-d(y)) + \frac{\pi}{2} \Theta(d(y)-a)\right]. \nonumber \\
\end{eqnarray}  
The constant $\tilde{N}_y$ ensures that the distribution function is properly normalized. The Heaviside theta function $\Theta(q)$ is defined such that $\Theta(q) = 0$ for values of $q$ less than zero, and $\Theta(q) = 1$ for $q>0$. In Fig.~3(b), we show the distribution of particle centers across the channel cross-section for various channel widths. It becomes apparent that the effects of confinement are pronounced, remaining evident even when the channel width is significantly larger than the largest particle diameter.

\subsubsection{Distribution of the Tilting Angle of a Passive Elliptical Particle in a Channel}
   As the maximum tilting angle \(\theta_c\) depends on the variable \(y\), which---at steady state---follows the equilibrium distribution \(\rho_{\text{eq}}(y)\), one can derive the corresponding probability distribution \(\chi(\theta_c)\) for \(\theta_c\). Using the distribution of \(y\) given in Eq.~(\ref{py}), we obtain,
% As the maximum tilting angle $\theta_c$ is a function of $y$, which is having a distribution $\rho_{\text{eq}}(y)$ at steady the state. Therefore, one can derive an expression for distribution of $\theta_c$, $\chi(\theta_c)$ for the  distribution of $y$ given by the Eq.~(\ref{py}). We obtain, 
\begin{eqnarray}\label{p-theta-c}
\chi(\theta_c) = \frac{ N_{\chi} \theta_c (a^2 - b^2) \sin \theta_c \cos \theta_c}{\sqrt{ b^2 + (a^2 - b^2) \sin^2 \theta_c }}.
\end{eqnarray}
Here $\theta_c$ is restricted within the range, $ 0 \le \theta_c \le \theta_{max}$ and $N_{\chi}$ is the normalization constant ensuring \( \int \chi(\theta_c) d\theta_c = 1 \). %If \( L = a \), the upper limit becomes \( \pi/2 \).
 Further, for a rod like particle with $a\gg b$, $\chi(\theta_c)$ assumes the following simplified form, 
\begin{eqnarray}\label{p-theta-cs}
\chi(\theta_c) \approx  \frac{ \theta_c \cos \theta_c}{\theta_{m}\sin\theta_m+cos\theta_m-1}, \quad 0 \le \theta_c \le \theta_m .
\end{eqnarray}
where, $\theta_m = \arcsin(\Delta/2a).$ %To estimate diffusion of an elliptical particle in the long time limit, when particle undergoes both the rotational and translational diffusion under geometric constraints due to confinement.

\subsubsection{Equilibrium Orientation Distribution of a Diffusing Passive Elliptical Particle in a Channel}
It is apparent from Eq.~(\ref{dis-final-free-theta}) that, for a given fixed position of the particle where for that location maximum tilting angle is $\theta_c$, the distribution in the long-time limit is given by $p_{eq}(\theta,\theta_c)=1/2\theta_c$. Furthermore, the $\theta_c$ follow the distribution is given Eq.~(\ref{p-theta-c}). Thus averaging over $\theta_c$, produces marginal probability, 
\begin{eqnarray}\label{p-theta-eq}
p_{eq}(\theta) &=& \int_{|\theta_c|}^{\theta_{max}} p_{eq}(\theta,\theta_c) \chi(\theta_c) d\theta_c \nonumber \\
 &=& N_{p} \left( {\Delta}/{2} - \sqrt{ b^2 + (a^2 - b^2) \sin^2 \theta } \right)
\end{eqnarray}
where $N_p$ is the normalization constant. The above equation holds for \( 0 \le |\theta_c| \le \theta_{max} \), with \( \theta_{max} = \arcsin[ \sqrt{(\Delta^2/4 - b^2)/(a^2 - b^2) } ] \), and \( b < \Delta/2 \le a \). In the limit, $a \gg b$, Eq.~(\ref{p-theta-eq}) can be simplified as, %$p_{eq}(\theta) =N_{p} (\Delta/2 - a\sin\theta)$. 
\begin{eqnarray}
p_{\text{eq}}(\theta)\approx
\left[{\displaystyle \Delta\,\arcsin\!\Big({\Delta}/{2a}\Big)}\right]^{-1}\left({\displaystyle {\Delta}/{2}-a|\sin\theta|}\right)
\end{eqnarray}

In Fig.~4, we present the stationary distribution of particle orientation for various channel widths. The Eq.~(\ref{p-theta-eq}) loses its validity when $\Delta > 2a$. Under this condition, the distribution can be expressed as a blend of two distinct types. When the particle's center resides within a distance $a$ from the wall, the stationary orientational distribution is aptly described by Eq.~(\ref{p-theta-eq}). However, as the particle ventures beyond this threshold, its orientation distribution becomes uniform. If we normalize the distribution function across the interval $-\pi/2 \to \pi/2$, we can write the generalized distribution function as follows, 
\begin{eqnarray}\label{p-theta-eq-gen}
p_{eq}(\theta) &=&   \frac{ p_1 \left[a - \sqrt{b^2 + (a^2 - b^2)\sin^2\theta} \right]}{a \left[ \pi - 2 E\!\left( \sqrt{1 - {b^2}/{a^2}} \right) \right]}+\frac{(1-p_1)}{\pi}\nonumber \\
\end{eqnarray}
where \( E(k) = \int_0^{\pi/2} \sqrt{1 - k^2 \sin^2 \theta}\, d\theta \) is the complete elliptic integral of the second kind.
Here, $p_1$ denotes the probability of locating the particle within a distance $a$ from the wall, which can be estimated using Eq.~(\ref{py-gen}). Nevertheless, deriving a closed-form expression for $p_1$ poses a challenge. In the extreme scenario where $a \gg b$, we develop an expression for $p_1$ (detailed in appendix \ref{A}). In this limiting case Eq.~(\ref{p-theta-eq-gen}) can be simplified as, 
\begin{eqnarray}\label{p-theta-eq-lim}
p_{eq}(\theta) \approx   \frac{\Delta -2a|\sin\theta|}{\pi \Delta - 4a}
\end{eqnarray}
In Fig.~4, we compare the simulation results with the theoretical predictions. They are in excellent agreement. As expected, when the channel width is much larger than the particle's largest diameter, i.e., $\Delta \gg 2a$, Eq.~(\ref{p-theta-eq-lim}) gives a uniform distribution, $p_{eq}(\theta) \approx 1/\pi$.

\begin{figure}[tp]
\centering \includegraphics[width=8cm]{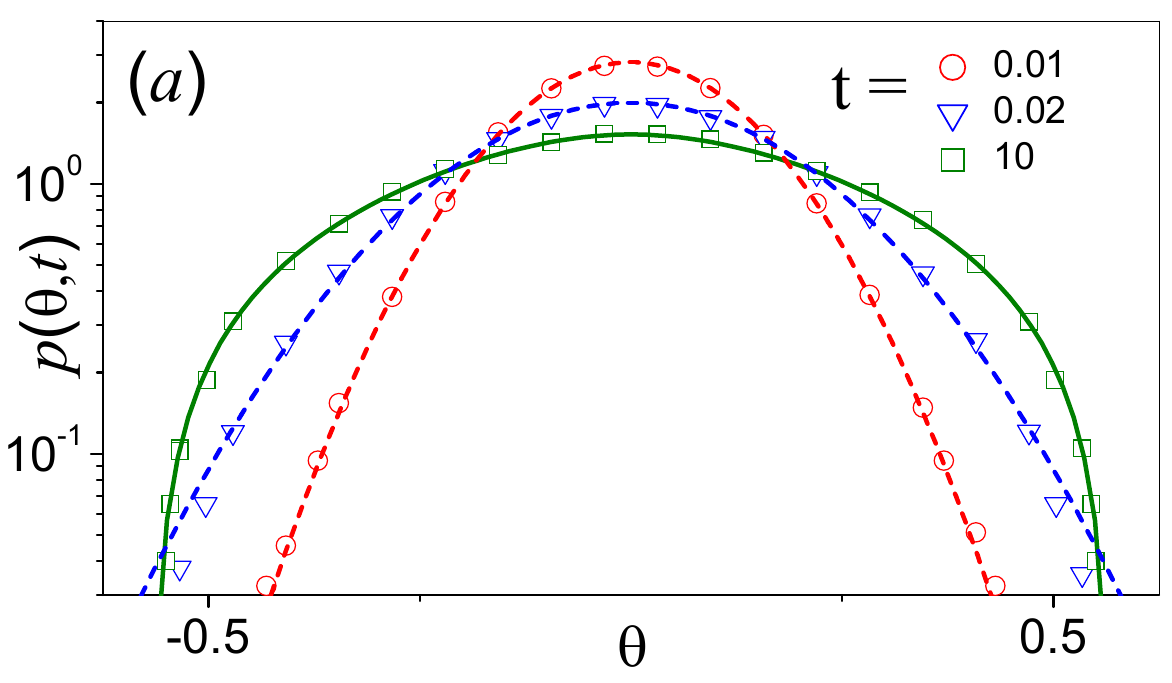}
\centering \includegraphics[width=8cm]{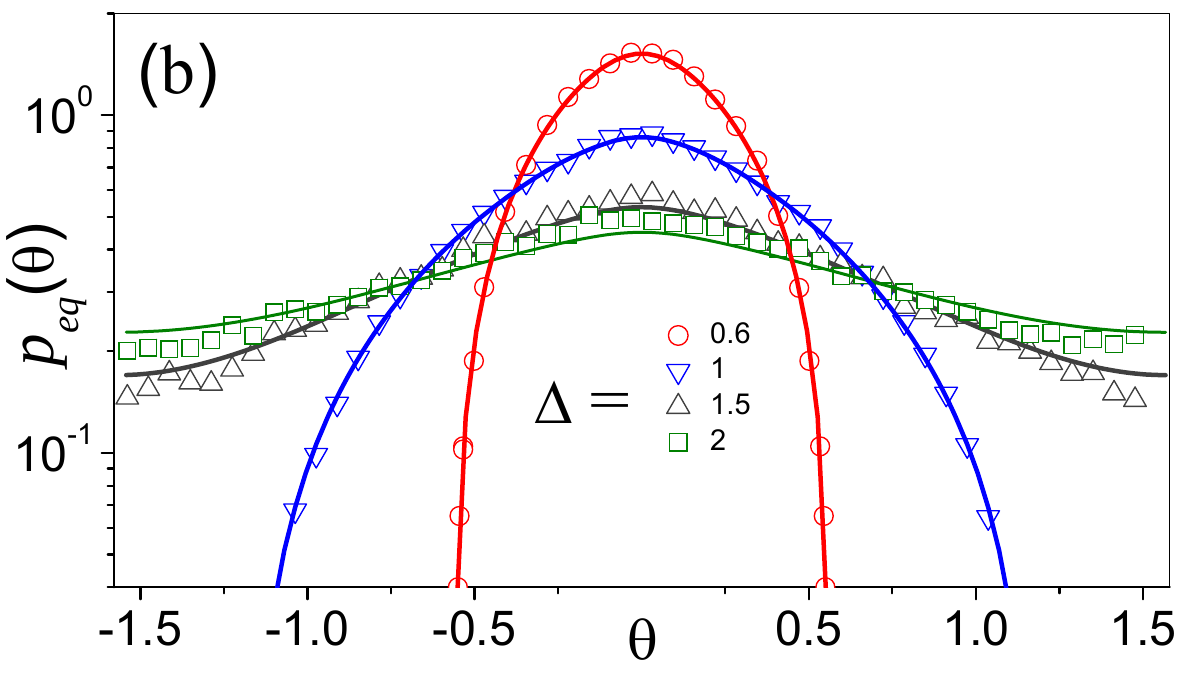}
%\centering \includegraphics[width=8cm]{Fig1cde.pdf}
\caption{ (Color online)
(a) Probability density function $p(\theta,t)$ at different times (see legends).  At $t=0$, the elliptical particle is placed at the centre of the channel with $\theta=0$. The dotted lines and dashed lines are the analytical estimates in the limit $t\to 0$ [given by Eq.~(\ref{dis-final-free-theta})] and $t\to \infty$ [given by Eq.~(\ref{p-theta-eq})], respectively.  (b) Stationary probability density function $p_{eq}(\theta)$ of particle orientation for different channel cross-sections (see legends). Symbols are numerical results and solid lines represent Eq.~(\ref{p-theta-eq-gen}).  The simulation parameters (unless otherwise specified in the legends): $\Delta=0.6, \; a=0.54, \; b = 0.09, \; v_0 = 0,\; D_{\theta} = 1$ and $D_a =0.2, D_b = (b/a)D_a$.  \label{F1}}
\end{figure}

\subsection{Impact of Self-propulsion on Position and Orientation Distribution of an Elliptical Particle}
So far, we have discussed the stationary distribution of the particle's center, \(\rho_{eq}(y)\), and orientation \(p_{eq}(\theta)\) for passive particles. A question remains: do these expressions hold for self-propelled particles? Figures 5(a-b) depict stationary distributions, \(\rho_{st}(y)\) and \(p_{st}(\theta)\), for varying self-propulsion velocities and their orientations relative to the particle's body frame (major axis), and the rotational diffusion constant. The simulation results show that, in contrast to the case of a passive elliptical disk, the stationary properties strongly depend on the rotational diffusion. For very slow rotational dynamics, the active particle tends to accumulate at the wall in spite of having low configurational degeneracy, \(\theta_c\). %In the opposite limit, the distribution is dominated by the availability of configurational entropy. 

The probability density function \(P(y,\theta,t)\) that describes the active elliptical particle's position \(y\) %(distance from the center)
 and orientation \(\theta\) evolves according to the Fokker-Planck equation,
\begin{eqnarray}\label{Fokker-1}
\frac{\partial P}{\partial t} = -v_0 \frac{\partial [\sin(\theta+\phi) P]}{\partial y} + D_{t}(\theta)\frac{\partial^2 P}{\partial y^2}+D_{\theta}\frac{\partial^2 P}{\partial \theta^2}
\end{eqnarray}
Where $v_0\sin(\theta+\phi)$ is the component of the self-propulsion force that pushes the particle against the walls, and $D_t(\theta)$ is the transverse diffusion coefficient, which depends on the orientation. It is difficult to find an analytic solution of the above equation in a closed form, even in the stationary limit, $P_{st}(y,\theta)$. However, we derive simplified expressions in  limiting situations: very slow  and  fast rotational diffusion limits. 
\newline (a){ \it Very slow rotational diffusion} --- When the self-propulsion force is strong and rotational diffusion is very slow, particles spend most of their time on the wall. As $D_\theta$ is very small, ignoring the rotational diffusion part from Eq.~(\ref{Fokker-1}), we obtain the stationary orientation and position distribution,
\begin{eqnarray}\label{py-theta-t}
P_{st}(y,\theta) \approx N_{st}(\theta) \exp\left[\frac{y v_0 \sin(\theta+\phi)}{D_t(\theta)}\right].
\end{eqnarray}
The transverse thermal diffusion $D_t(\theta)$ can be extracted from the diffusion tensor~(\ref{diff-tensor}),   
\begin{eqnarray}\label{py-gen-Dyy1}
D_t(\theta) = D_{yy}(\theta) &=& D_{+}-D_{-}  \cos 2\theta 
\end{eqnarray}
Further, \( N_{st}(\theta) \) is the orientation normalization factor. For \( D_\theta = 0 \), angular redistribution between different orientations gets frozen; as a result, the probability distribution for each orientation is independently conserved depending upon the geometric constraints. In this situation \( N_{st}(\theta) \) is determined by the initial marginal probability $p(\theta,0)$ [see appendix \ref{p-dis-low-D-th}]. %However, for very small but finite \( D_\theta\), the problem cannot be reduced to an independent normalization for each $\theta$.  This situation.
But we cannot use independent normalization for each orientation when $D_\theta$ is very small but not exactly zero. In this situation, we have two options: (i) the most accurate one is again the orientation-dependent normalization factor, which may be determined self-consistently from the full stationary equation. (ii) The second option is a constant normalization.

The marginal probabilities are,
\begin{eqnarray}\label{py-theta-m1}
\rho_{st}(y) &=& \int_{-\theta_c(y)}^{+\theta_c(y)} P_{st}(y,\theta) d \theta,
\end{eqnarray} 
and, 
\begin{eqnarray}\label{py-theta-m2} 
p_{st}(\theta) &=& \int_{-y_{\rm m}(\theta)}^{y_{\rm m}(\theta)} P_{st}(y,\theta) dy
\end{eqnarray}  
Where $y_{\rm m}(\theta)$ is the closest allowed position of the particle center with respect to the wall for a given particle orientation $\theta$. It can be represented as,
\begin{eqnarray}\label{py-theta-m3} 
y_{\rm m}(\theta) = \Delta/2-\sqrt{b^2+(a^2-b^2)\sin^2\theta}
\end{eqnarray} 
 %With a constant normalization approximation, Eq.~(\ref{py-theta-t}) can be justified as follows: the exponential factor represents a position-dependent weighting of different orientations due to self-propulsion. On the other hand, the integration limits in the marginal probabilities introduce effects of geometrical confinement that restrict the allowed orientations for a given transverse position, and the allowed transverse position for a given orientation.

We restrict our analysis for a constant-normalization approximation of Eq.~(\ref{py-theta-t}). It can be justified as follows: the exponential factor represents a position-dependent weighting of orientations due to self-propulsion. On the other hand, the integration limits in the marginal probabilities introduce effects of geometrical confinement that restrict the allowed orientations for a given transverse position, and the allowed transverse position for a given orientation. For $v_0 =0$, the exponential factor becomes unity, and one can easily recover marginal probabilities, Eqs.~(\ref{py}) and (\ref{p-theta-eq}) for the passive particle case.

Equations~(\ref{py-theta-t}-\ref{py-theta-m2}) demonstrate the dynamic interplay between self-propulsion forces, temperature fluctuations, and the geometrical constraints imposed by the channel’s walls, illuminating how these factors shape the behavior of the particle within its confined environment. Note that the validity of this estimation is restricted to situations that strictly adhere to the restriction  $l_\theta \gg \Delta$ and $v_0 \Delta/2 \gg D_t(\theta)$. Results based on Eq.~(\ref{py-theta-t}-\ref{py-gen-Dyy1}), denoted by solid lines in Fig.~5(a-c), are in good agreement with the simulation data indicated by symbols.  Note that as the self-propulsion velocity approaches zero, as per Eq.(\ref{py-theta-t}), $P_{st}(y,\theta)$  reaches a constant value.  Consequently, it can be readily verified that, in this limit, Eq.~(\ref{py-theta-m1}-\ref{py-theta-m1})  converge to the behavior observed in the case of a passive disk.

%Our simulation data is well accord with prediction based on the Eqs.(\ref{py-theta-t}-\ref{py-gen-Dyy1}) in the very slow rotational diffusion and $v_0 \Delta/2 \gg D_t(\theta)$ [see Fig.5(a-c)]. 

Simulation results show that when the particle's length is significantly greater than the channel width, the stationary distribution of orientation and position remains almost insensitive to \(v_0\) if the self-propulsion velocity is directed along the particle's major axis (\(\phi = 0\) or \(\pi\)) [see insets of Fig. 5(a) and Fig. 5(b)]. This is due to the fact that, in this case of a prolate-type self-propelled particle, the component of \(\vec{v_0}\) is not strong enough to press the particle against the wall due to the small tilting angle in the channel. Thus, here the particle-wall interaction has no impact.  
On the other hand, for other orientations of \(\vec{v_0}\) with respect to the particle's body frame (\(\phi \neq 0\)), the behavior differs noticeably. As the self-propulsion velocity is directed along the minor axis, it pushes the particle against the walls. Thermal fluctuations along the minor axis attempt to move the particle away from the wall. However, particles preferably stay near the wall as long as the self-propulsion velocity is much stronger than the average thermal velocity.

(b){ \it Very fast rotational diffusion} --- When rotational relaxation is much faster than translational motion or other relevant time scales of the system. For a given position $y$, particle's orientation rapidly equilibrates over the allowed interval \( \theta \in \left[ -\theta_c(y), +\theta_c(y) \right] \). This allow to assume a useful adiabatic approximation. In this limit, stationary distribution [see Appendix (\ref{p-dis-large-D-th})] is given by,
\begin{eqnarray}\label{D_theta-large-t8}
\rho_{st}(y)=A \theta_c(y)
\exp\left[\int^y\frac{F_{\mathrm{av}}(y')}{D_{\mathrm{av}}(y')}\,dy'\right],
\end{eqnarray}
where, 
\begin{eqnarray}\label{D_theta-large-t5}
F_{av}(y) &=& \frac{v_0 \sin\phi\,\sin\theta_c(y)}{\theta_c(y)}, \\
D_{\mathrm{av}}(y) &=&D_{+}-\frac{D_{-}\sin2\theta_c(y)}{2\theta_c(y)},
\end{eqnarray}
And the constant \(A\) can be estimated by the normalization condition. For a given position of the particle center, the orientation is uniformly distributed; however, the average orientation distribution, averaged over the distribution of the particle's position, is given by
\begin{eqnarray}\label{D_theta-large-t9}
&& p_{st}(\theta) = \int P_{st}(y,\theta) dy = \int_{-y_m(\theta)}^{+y_m(\theta)} \frac{\rho_{st}(y)}{2\theta_c(y)} dy.  
 %&=& \frac{A}{2} \int_{\theta_c(y)\geq |\theta|}
%\frac{1}{\theta_c(y)D_{\mathrm{av}}(y)}
%\exp\left[\int^y \frac{F_{\mathrm{av}}(y')} {D_{\mathrm{av}}(y')} \,dy' \right]dy \nonumber 
\end{eqnarray}
Our simulation results for large $D_\theta$, in Fig.5(c), is well accord with analytic estimates Eq.~(\ref{D_theta-large-t8}) and  Eq.~(\ref{D_theta-large-t9}). Interestingly, when $\phi = 0$, the marginal distributions, $\rho_{st}(y)$ and $p_{st}(\theta)$, converge to the scenario of a passive disk.

The above discussion is restricted to $2a > \Delta $. When the particle's largest diameter is smaller than the channel width, the stationary distribution function shows notable features that yield interesting unbiased transport properties. It has been detailed in Sec.~III F.

\begin{figure}[tp]
\centering \includegraphics[width=8cm]{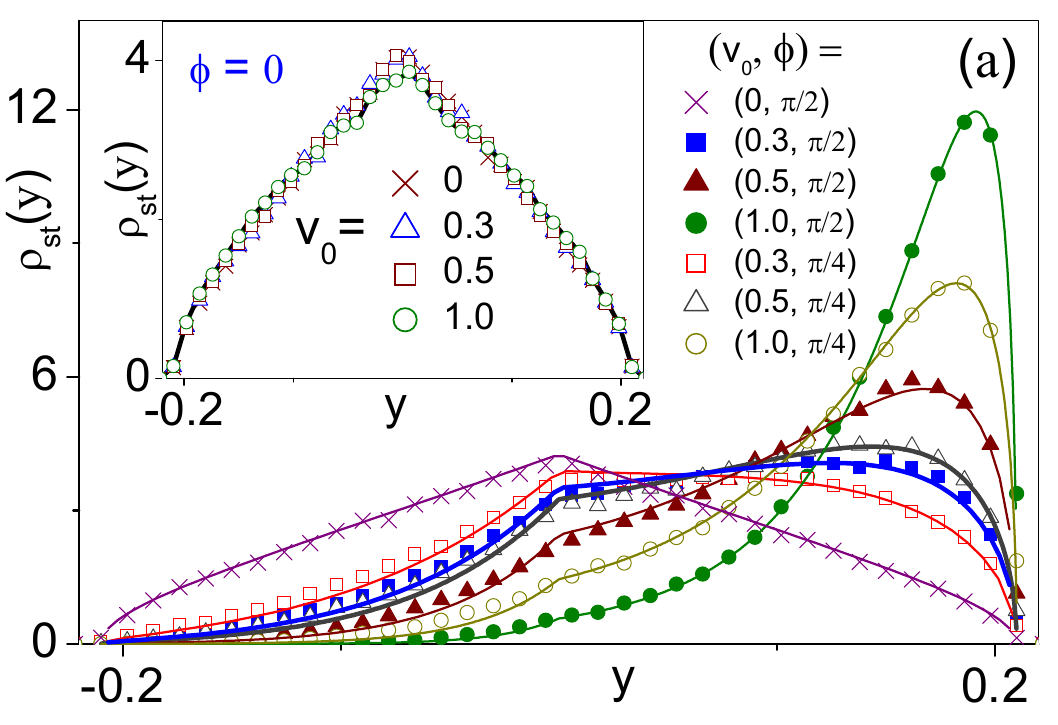}
\centering \includegraphics[width=8cm]{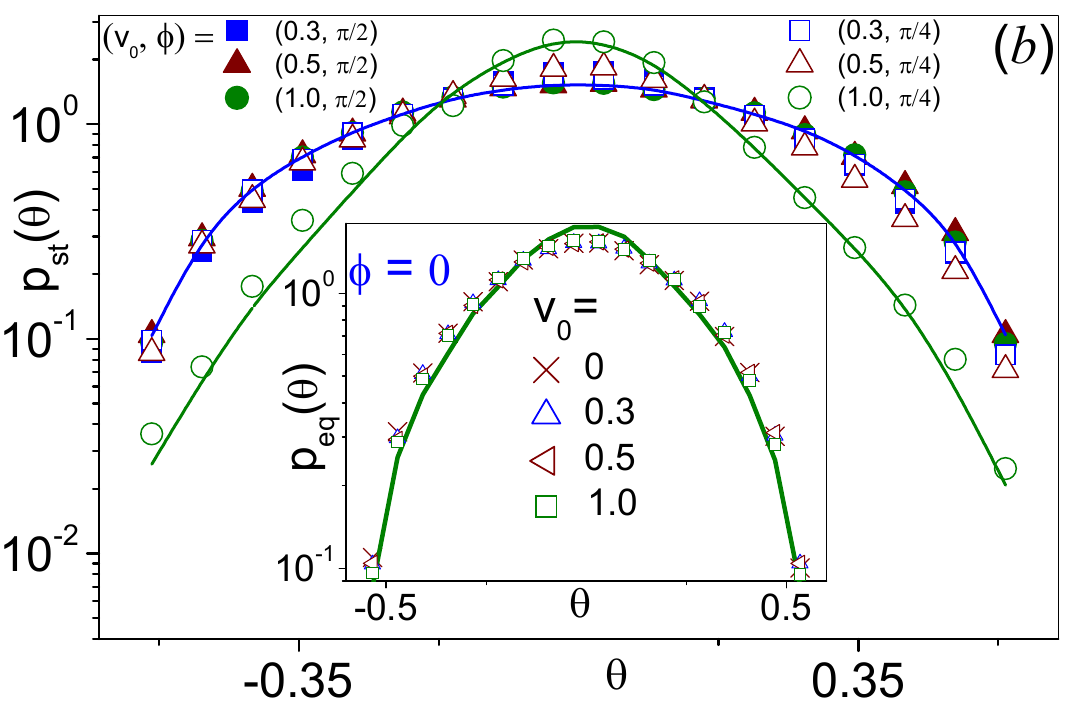}
\centering \includegraphics[width=8.5cm]{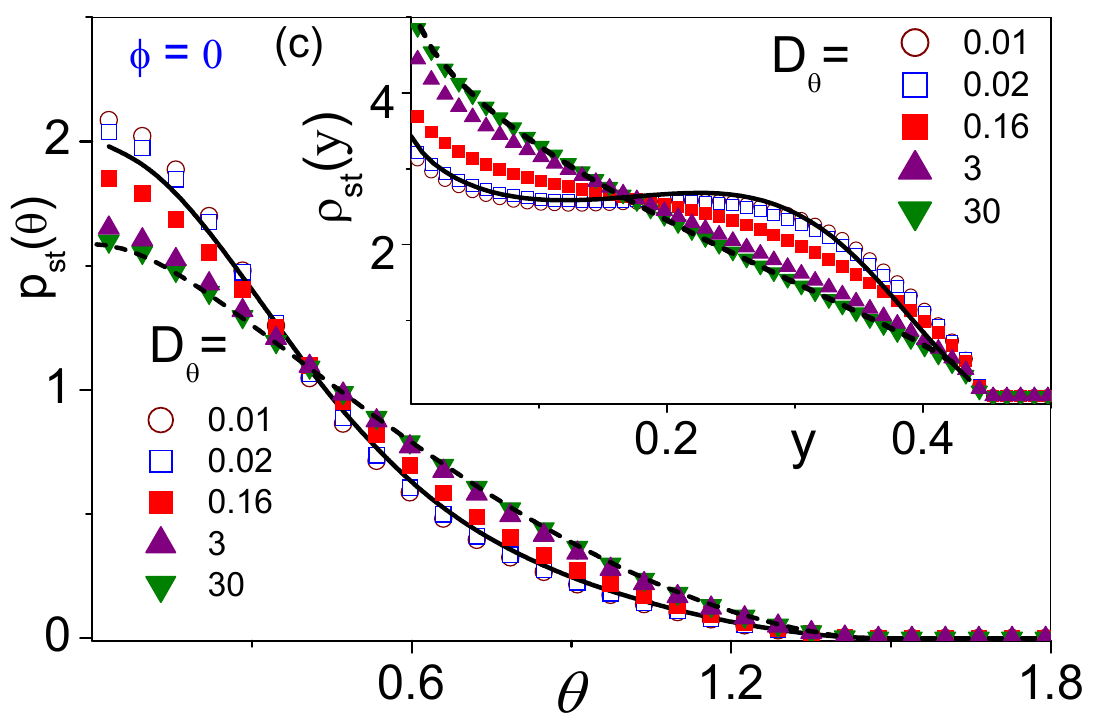}
%\centering \includegraphics[width=8cm]{Fig1cde.pdf}
\caption{ (Color online)
(a) The stationary probability density function \(\rho_{st}(y)\) for various self-propulsion velocity directions (relative to the particle's body frame) and their amplitudes (see legends).  The inset depicts \(\rho_{st}(\theta)\) for different self-propulsion velocity amplitudes when \(\vec{v_0}\) is directed along the particle's major axis.   (b) \(p_{st}(\theta)\) for different self-propulsion velocities and their orientations relative to the particle's body frame. The inset shows \(p_{st}(\theta)\) when \(\phi=0\). (c) \(\rho_{st}(y)\) (main panel) and  $p_{st}(\theta)$ for $\phi=0$, and larger channel width when self-propulsion impact is apparent.  For all panels,  symbols represent simulation data, while the solid lines are estimations based on Eq~(\ref{py-theta-m1}) and Eq.~(\ref{py-theta-m2}). The dashed line present estimation based on Eq.~(\ref{D_theta-large-t8}) [panel (c) inset] and Eq.~(\ref{D_theta-large-t9}) [panel (c)]. For panels (a-b), $D_\theta = 0.1$. The legends display $D_\theta$ values for panel (c).  The simulation parameters (unless otherwise specified in the legends) are \(\Delta=0.6\), \(a=0.54\), \(b=0.09\), \(D_a=0.2\), and \(D_b=(b/a)D_a\).  \label{F5}}
\end{figure}

\begin{figure}[tp]
\centering \includegraphics[width=8cm]{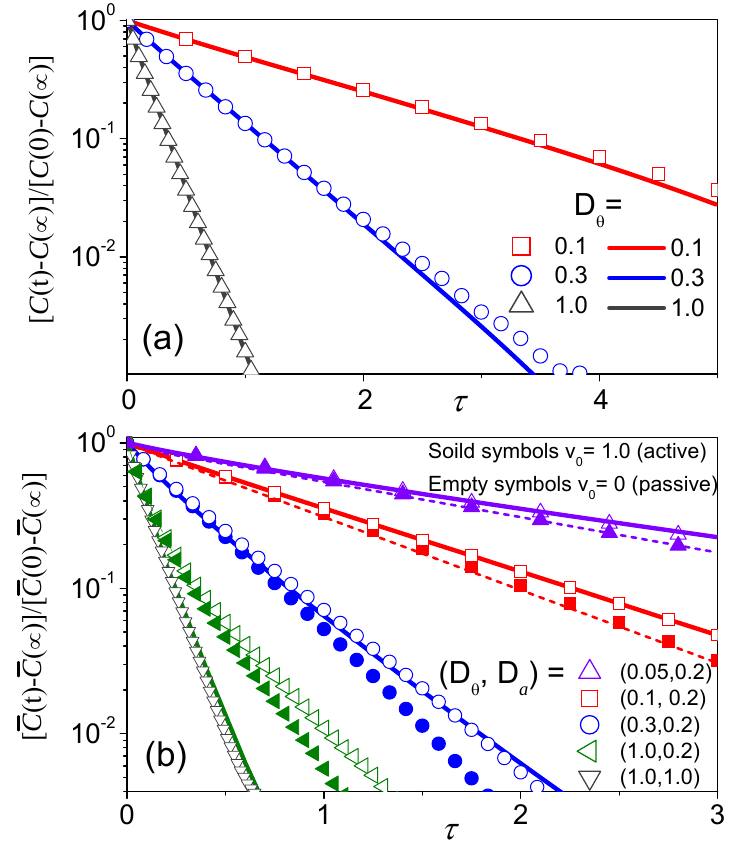}
%\centering \includegraphics[width=8cm]{Fig5b.pdf}
%\centering \includegraphics[width=8cm]{Fig1cde.pdf}
\caption{ (Color online)
(a) Normalized connected autocorrelation function of a passive particle for different rotational diffusion constants (see legends) when the particle is restricted to move along the centre of the channel axis (i.e., the y-coordinate of the particle's centre is fixed at y=0). The solid lines are analytical results based on Eq.~(\ref{auto-cos_theta}). The empty symbols and solid symbols respectively represent simulation results with and without self-propulsion.    (b) Autocorrelation function $\tilde{C}(\tau)$ when the particle centre can diffuse across the channel (the y-coordinate of the particle's centre is not fixed).  Here, solid lines represent analytical results using Eq.(\ref{auto-cos_theta-av}) and Eq.(\ref{py}). Dashed lines are analytical estimates based on Eq. ~ (\ref{auto-cos_theta-av}) and Eq. ~ (\ref{py-theta-m1}), with constant normalization in Eq. ~ (\ref{py-theta-t}).
Parameters unless otherwise mentioned in the legends: $b=0.09, \; a/b = 6, \; D_a = 0.2, \; \Delta = 1.02, \; v_0 = 1,\; \phi = 0$.  \label{F6}}
\end{figure}

%\begin{figure}[tp]
%\centering \includegraphics[width=8cm]{Fig7.pdf}
%\centering \includegraphics[width=8cm]{Fig5b.pdf}
%\centering \includegraphics[width=8cm]{Fig1cde.pdf}
%\caption{ (Color online)
%(a) Mean square displacement, $ MSD = \langle x^2 \rangle - \langle x \rangle^2 $, of an elliptical passive particle as a function of time for different channel width (see legends). The dotted and dsshed lines respectively represent two extreme limits, $MSD = 2D_a t$ and $MSD = 2D_{+} t$.  (b) Diffusion constant of a passive elliptical particle as a function of channel width for different rotational constant when particle's centre is restricted to move with y = 0 (along channel centre line).  The dashed lines represent analytical result based on Eq.~(\ref{p-msd2}). (c) Similar plots as pannel (b), but for different particle's geometry (see legends) and here particle centre can also move along parpendicular direction of channel. (d) Similar plots as (c), but different values rotational diffusion constants (see legends).  The simulation parameters (unless otherwise specified in the legends) are \(\Delta=1.07\), \(a=0.54\), \(b=0.09\), \(D_{\theta}=1\), and \(D_a=0.2\), \(D_b=(b/a)D_a\).  \label{F7}}
%\end{figure}

\subsection{Rotational Relaxation of Elliptical Particles in the Channel}
%Unbiased transport features of an elliptical particle depend on the rotational relaxation time. 
To examine how an elliptical particle's orientation relaxes within a narrow channel, we numerically calculate the autocorrelation function, \( C_{\rm cos}(\tau) = \langle \cos\theta(0)\cos\theta(\tau)\rangle \). Simulation results show that $C_{\rm cos}(\tau)$ first decays exponentially; then, in the long-time limit, it reaches a constant value as long as the particle's major axis is larger than the channel width. %Because of geometric constraints, the particle's orientation always evolves in a stationary alignment imposed by confinement.
As \( C_{\rm cos}(\tau) \) approaches a non-zero constant, to characterize the rotational relaxation time, we define the normalized connected autocorrelation, \( \overline{C}_{\rm cos}(\tau) = [C_{\rm cos}(\tau) - C_{\rm cos}(\infty)]/[C_{\rm cos}(0) - C_{\rm cos}(\infty)] \). Figure 6(a, b) depicts \( \overline{C}_{\rm cos}(\tau) \) for different rotational diffusion constants. We considered the cases of a fixed particle wall distance, a diffusing particle center, and the presence and absence of self-propulsion. 

%Unbiased transport features of an elliptical particle depend on the rotational relaxation time. To examine how an elliptical particle's orientation relaxes within a narrow channel, we numerically calculate the autocorrelation function, $C(\tau) = \langle \cos\theta(0)\cos\theta(\tau)\rangle$. Simulation results show that the autocorrelation function first exponential decay, then, in the long-time limit, reaches a constant value as long as the particle's major axis is larger than the channel width. Due to geometric restrictions, the particle never loses its orientation memory completely. As $C(\tau)$ approaches a non-zero constant, to characterize rotational relaxation time, we define the normalized connected autocorrelation, $\overline{C}(\tau) =[C(\tau)-C(\infty)]/[C(0)-C(\infty)] $. Figure 6(a,b) depicts, $\overline{C}(\tau)$ for different rotational diffusion constants. We considered the cases of a fixed particle wall distance, a diffusing particle center, and the presence and absence of self-propulsion.  

The geometric constraints in the channel make translational and rotational motion coupled; the stationary correlation function is given in its most general form by  
\begin{eqnarray}\label{cor-gen-Dyy1}
C_{\rm cos}(\tau) &=&\int d\theta_0 dy_0  \cos\theta_0  P_{st}(y_0,\theta_0)  \int d\theta_1 dy_1 \cos\theta_1   \nonumber \\
&\times & 
P(y_1,\theta_1,t \mid y_0,\theta_0,0), 
\end{eqnarray}
where \( P_{st}(y_0,\theta_0) \) is a stationary distribution of Eq.~(\ref{Fokker-1}). Also, the transition probability \( P(y,\theta,t \mid y_0,\theta_0,0) \) satisfies the Fokker-Planck equation~(\ref{Fokker-1}) with Neumann boundary condition (\ref{boundary_cond1}). Finding the general expression of \( C(\tau) \) is a formidable task. To understand key features of rotational relaxation processes, we consider simplified limiting situations where we can derive an analytic form of the correlation.     

% where, $P_{st}(y_0,\theta_0)$ is a stationary distribution of Eq.~(\ref{Fokker-1}). Also, the transition probability $P(y,\theta,t \mid y_0,\theta_0,0)$  satisfies Fokker-Planck equation~(\ref{Fokker-1})  with Neumann boundary condition (\ref{boundary_cond1}). Finding the general expression of $C(\tau)$ is a formidable task. To understand key features of rotational relaxation processes, we consider simplified limiting situations where we can derive an analytic form of the correlation.       

First, we consider the particle's y-coordinate fixed at the channel centre. So it can diffuse only along the channel axis without transverse diffusion. We further restrict to the passive-particle case, $v_0 = 0$.  The ellipse is restricted to rotate within the range \([-\theta_c, +\theta_c]\) [see Eq.(\ref{theta-c})]. Using the eigenfunction expansion of the transition probability density for the rotational diffusion process with Neumann boundary conditions (reflecting walls at $-\theta_c \; {\rm  and }\; \theta_c$), we obtain the autocorrelation function $C_{\rm cos}(\tau)$ of the following form,

%for this restricted rotational diffusion between reflecting walls  under the assumption of stationarity, so it depends only on the time difference \(\tau = |t - t'|\). The equilibrium distribution is uniform: \(p_{\text{eq}}(\theta) = 1/(2\theta_c)\) for \(\theta \in [-\theta, \theta]\). The autocorrelation function is computed using the eigenfunction expansion of the transition probability density for the diffusion process with Neumann boundary conditions (reflecting walls).

%The autocorrelation function is computed using the eigenfunction expansion of the transition probability density for the diffusion process with Neumann boundary conditions (reflecting walls). The eigenfunctions of the Laplacian operator with these boundary conditions are \(\phi_0(x) = 1/\sqrt{2L}\) (constant) and \(\phi_n(x) = \sqrt{1/L} \cos(n\pi x / L)\) for \(n \geq 1\), with corresponding eigenvalues \(\lambda_n = -D (n\pi / L)^2\) for \(n \geq 1\) and \(\lambda_0 = 0\).

%Expanding \(\cos(x)\) in this eigenbasis and using the orthogonality of the eigenfunctions with respect to the equilibrium measure, the autocorrelation function is:
%\[\langle \cos(x(t)) \cos(x(t')) \rangle = \frac{\sin^2 L}{L^2} + \frac{2 \sin^2 L}{L^2} \sum_{n=1}^{\infty} \frac{e^{-D (n\pi / L)^2 |t - t'|}}{\left(1 - (n\pi / L)^2\right)^2}.\]

\begin{eqnarray}\label{auto-cos_theta}
C_{\rm cos}(\tau,\theta_c) = \frac{\sin^2 \theta_c}{\theta_c^2} \left[ 1 + 2 \sum_{n=1}^{\infty} \frac{e^{-D_\theta n^2 \pi^2 \tau / \theta_c^2}}{\left(1 - \frac{n^2 \pi^2}{\theta_c^2}\right)^2} \right].
\end{eqnarray}
The details of the derivation are given in Appendix \ref{Auto-cos}. In Fig.~6(a), we present the autocorrelation function $C_{\rm cos}(\tau)$ for different rotational diffusion constants. Our simulation data agree well with our analytical result Eq.~(\ref{auto-cos_theta}). In the long time limit , only $n=0$ mode prevails, the $C_{\rm cos}(\tau,\theta_c)$ converge to $\sin^2\theta_c/\theta_c^2$ which is $\langle \cos\theta \rangle_{eq}^2$. In the opposite limit, $\tau= 0$, as expected,  $C_{\rm cos}(0,\theta_c)=\langle \cos^2\theta \rangle_{eq} = 1/2+\sin(2\theta_c)/4\theta_c$.

For a particle with transverse diffusion, the tilting angle $\theta_c$ is not fixed. It varies over the range $0<\theta_c\leq \theta_{max}$. In this situation, the correlation function is obtained by appropriate averaging. For slow rotational diffusion and fast transverse relaxation, one can assume that transverse and rotational motion are decoupled. This offers a quasi-equilibrium-type situation.  In this limit, the correlation is obtained by averaging using the equilibrium distribution (\ref{py}),
 \begin{eqnarray}\label{auto-cos_theta-av}
\tilde{C}_{\rm cos}(\tau) = \int^{y_{max}}_{y_{min}} \rho_{st}(y) C_{\rm cos}(\tau,\theta_c(y)) dy
\end{eqnarray} 
Our simulation data, presented in Fig. 6(b), agree well with estimates from the above equation when the transverse relaxation time $\tau_y \approx \Delta^2/4D_{+}$ is much less than $\tau_\theta$.   It is apparent from the plots that the decay of correlation is exponential, where the contribution of eigenstate \( n=1 \) is overwhelmingly large.  For slow transverse relaxation, the above estimation can explain only short-time behaviors. For a self-propelled particle, as expected, correlation decays faster as the particle preferably stays near the wall with more restriction on rotation and less rotational degeneracy, $\theta_c$. This increases eigenvalues   \( 1/\tau_n = n^2 \pi^2 D_\theta /\theta_c^2 \) leading to a faster decay. For $\tau_y \ll \tau_\theta$, estimation based on Eq. ~ (\ref{auto-cos_theta-av}) and Eq. ~ (\ref{py-theta-m1}) well accord with simulation results  in Fig.6(b) [solid symbols].

The estimates of rotational relaxation above apply to a passive swimmer. In contrast, for an active elliptical disk, the rotational dynamics is notably different due to particle-wall interactions. With an arbitrary self-propulsion direction $\phi$ relative to the particle's body frame, the autocorrelation function that characterizes the particle's rotational dynamics is:  
$C_{t}(\tau) =\langle \cos(\theta(\tau)+\phi)\cos(\theta(0)+\phi) \rangle$.
However, for a fixed particle-wall distance, our simulation results show that it weakly depends on the self-propulsion. So, ignoring self-propulsion-induced particle-wall interaction, the rotation relation of a self-propelled particle can be expressed as [see for details Appendix \ref{diffusion-1}], 
\begin{eqnarray}\label{C-total}
C_t(\tau)&=&\cos^2\phi \; C_{\rm cos}(\tau)  +\sin^2\phi \times \nonumber  \\ & & \sum_{\rm m=odd} \frac{m^2 \pi^2 \cos^2 \theta_c}{\theta_c^3 \left(1 - \frac{m^2 \pi^2}{2\theta_c^2}\right)^2} \exp\left[-\frac{n^2\pi^2 D_\theta}{2\theta_c}\right], 
\end{eqnarray}  
In contrast to the free-space relaxation, for restricted rotational motion in the channel, $\langle \cos\theta(\tau)\cos\theta(0) \rangle \neq \langle \sin\theta(\tau)\sin\theta(0) \rangle$.  The total autocorrelation $C_t(\tau)$ carries the contribution of odd modes of the angular propagator~(\ref{full-propagator}) as well. The expression~(\ref{C-total}) is for a fixed particle-wall distance.  In the very fast rotational diffusion limit, one can estimate the approximate autocorrelation for a diffusion particle-wall distance with averaging over the stationary distribution~(\ref{D_theta-large-t8}). However, such adiabatic averaging requires weak self-propulsion-induced particle-wall interactions.

For a prolate self-propelled particle in a narrow channel (where \( \theta_{max} \) is not large enough), the rotational correlation is very similar to that of a passive particle [see Fig.~6(b)]. However, for \( l_\theta \gg \Delta \) when active Brownian motion is dominated by sliding motion, the correlation function \( C(\tau) \) contains two dominating contributions due to bulk and wall sliding states. We have discussed this issue in detail in Sec. III F, in the context of diffusion.   

\begin{figure}[tp]
\centering \includegraphics[width=8cm]{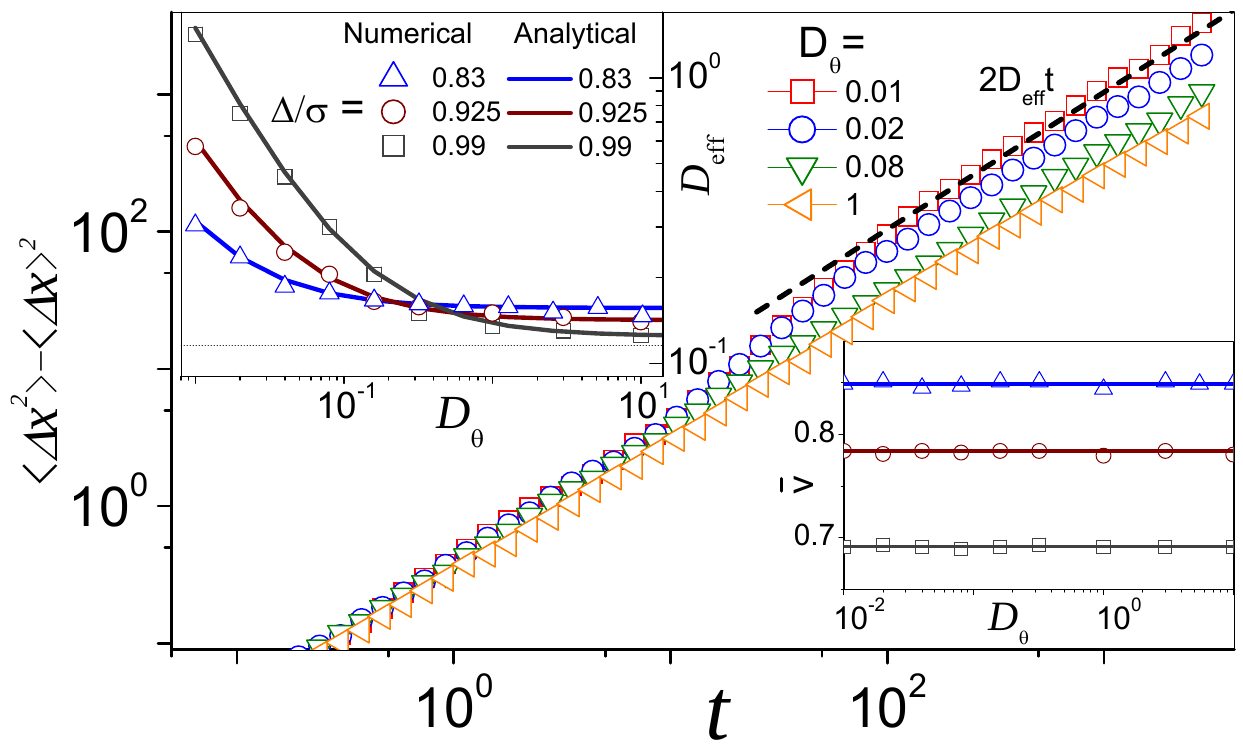}
%\centering \includegraphics[width=8cm]{Fig5b.pdf}
%\centering \includegraphics[width=8cm]{Fig1cde.pdf}
\caption{ (Color online)
(a) Dispersion around the mean, MSD $\langle \Delta x^2 \rangle - \langle \Delta x \rangle ^2$, as a function of time for different rotational diffusion constants when an active elliptical particle's centre is restricted to move along the channel centre ($y=0$), and at the beginning the particle is placed with $\theta_0 = 0$ at the begining.  Top left inset: effective diffusion versus rotational diffusion constant for different channel widths (see legends). Bottom right inset:  average velocity ($\overline{v}$) versus rotational diffusion constant for different channel widths. The dashed lines are estimates based on Eq.~(\ref{t-drift}) and (\ref{t-dif1}).  The simulation parameters (unless otherwise specified in the legends) are \(\Delta=1.07\), \(a=0.54\), \(b=0.09\), \(D_{\theta}=1\),  \(D_a=0.2\), $v_0 = 1$, $\phi = 0$ and \(D_b=(b/a)D_a\).  \label{F8}}
\end{figure}

\begin{figure}[tp]
\centering \includegraphics[width=8cm]{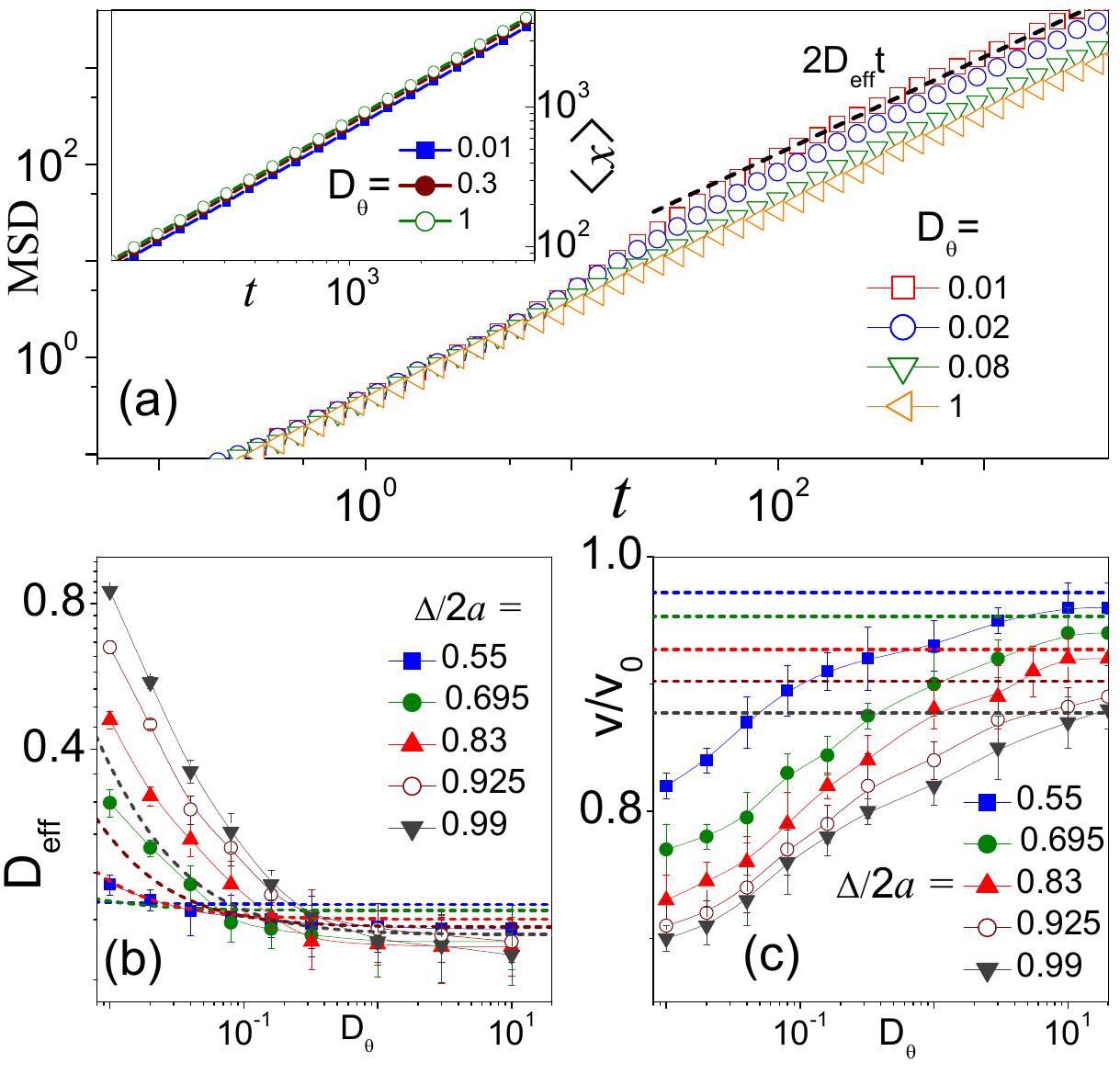}
%\centering \includegraphics[width=8cm]{Fig5b.pdf}
%\centering \includegraphics[width=8cm]{Fig1cde.pdf}
\caption{ (Color online)
Simulation results for a prolate active elliptical particle when the centre is also diffusing across the channel width. At the beginning, $\theta = 0$. (a) Dispersion around the mean, MSD =  $\langle \Delta x^2 \rangle - \langle \Delta x \rangle ^2$, as a function of time for different $D_\theta$. Inset: mean displacement, $\langle \Delta x \rangle$, as a function of time for different $D_\theta$ and the same initial condition as the main panel. (b) Diffusion constant as a function of $D_\theta$ for different channel widths. (c) $\overline{v}$ versus $D_\theta$ for different channel width. The dashed lines are estimates based on Eq.~(\ref{t2-active-av}) and (\ref{t2-drif-av}). The simulation parameters (unless otherwise specified in the legends) are \(\Delta=1.07\), \(a=0.54\), \(b=0.09\), \(D_{\theta}=1\), \(D_a=0.2\), $v_0 = 1$, \(D_b=(b/a) D_a \), and $\phi = 0$.   \label{F8}}
\end{figure}

\subsection{Translational diffusion}
The analysis presented in the previous sections equips us to explore the diffusion properties of an elliptical particle along the channel axis. %In Figures 7-8, we compare theoretical estimates of MSD and the diffusion constant with simulation results.
 The integration of the Langevin equations produces the following expressions,   
\begin{eqnarray}
\langle \Delta x\rangle&=& v_0\int_0^t dt_1\langle \cos\Delta\theta(t_1)\rangle  \label{t-mean1} \\
\langle \Delta x^2\rangle&=& v_0^2\int_0^t dt_1 \int_0^t dt_2 \langle \cos\Delta\theta(t_1)\cos\Delta\theta(t_2)\rangle  \nonumber \\
&+&\int_0^t dt_1 \int_0^t dt_2 \langle \xi_x(t_1)\xi_x(t_2)\rangle \label{t-msd1}
\end{eqnarray} 
Finding a general closed-form expression for \(\Delta x\) and \(\Delta x^2\) is challenging when an elliptical active particle is subjected to geometric constraints. Therefore, we analyze various limiting situations separately, which are analytically tractable.

\subsubsection{Diffusion of a Passive Elliptical Particle in the Channel} Let us begin our analysis by considering the case where \(v_0 = 0\). In this limit, the mean squared displacement is given by,
%As it is very difficult to find a general expression  for $\Delta x$ and $\Delta x^2$ in a closed-form when an elliptical active particle is subjected to geometric constraints. We separately  analyzed different limiting situations. 
%\newline{\it Diffusion of passive particle elliptical particle} --- Lets stat our analysis consider the case $v_0=0$. In this limit measurement displacement is given by,   
\begin{eqnarray}\label{p-msd1}
\langle \Delta x^2\rangle &=& 2D_{+} t + 2D_{-}\int_0^t dt_1\;\langle\cos2\theta(t_1)\rangle.
\end{eqnarray} 
 Note that the averaging, $\langle \cos\theta(t_1)\rangle$ is taken over rotational fluctuations $\xi_\theta$. Here, \(\theta(t_1)\) represents the orientation of the particle at time \(t = t_1\), starting with the orientation \(\theta_0\) at \(t=0\). We now evaluate the $\langle\cos2\theta(t)\rangle$ for restricted rotation of the elliptical particle using the probability distribution function (\ref{dis-final-free-theta}). It yields,   
\begin{eqnarray} \label{cos-av1}
\langle \cos 2\theta(t)\rangle &=& \int_{-\theta_c}^{+\theta_c} \cos 2\theta \; p(\theta,t) d\theta \nonumber \\
 &=& \frac{\sin 2\theta_c}{2\theta_c} + \sum_{n=1}^{n=\infty} \frac{K_n}{\theta_c} e^{-D_\theta \left(\frac{n\pi}{\theta_c}\right)^2 t}
\end{eqnarray}
where, 
\begin{eqnarray} 
K_n = \frac{4(-1)^{n+1} \theta_c^2 \sin(2\theta_c)}{n^2\pi^2 - 4\theta_c^2}
\end{eqnarray}
Recognize that Eq.~(\ref{cos-av1}) assumes a fixed particle-wall distance, as we utilize the probability density function~(\ref{dis-final-free-theta}) to derive this expression.  For $\theta_c = m\pi/2$ (where m is a non-zero positive integer), $K_n$ becomes undefined. However, taking the limit  $\theta_c \rightarrow m \pi/2$, one obtains $K_n=(m\pi/2) \;\delta_{mn}$. 

Now, making use of Eq.~(\ref{cos-av1}) in Eq.~(\ref{p-msd1}), the mean square displacement along the channel axis is given by 
\begin{eqnarray}\label{p-msd2}
\langle \Delta x^2\rangle &=& 2D_{+} t + 2D_{-}\frac{\sin 2\theta_c}{2\theta_c} t \nonumber \\
&+& 2D_{-} \sum_{n=1}^{n=\infty} \frac{\theta_c K_n}{ n^2 \pi^2 D_\theta} \left[1-e^{-D_\theta \left(\frac{n\pi}{\theta_c}\right)^2 t} \right]
\end{eqnarray}
We now examine this expression for two limiting situations: (i) for $\theta_c \rightarrow \pi/2$, when the particle can freely rotate, $K_n$ becomes $(\pi/2) \;\delta_{1n}$. Thus, as expected, the MSD expression (\ref{p-msd2}) reduces to the free-space diffusion form [i.e., Eq.~(\ref{x-msd-1}) with $v_0 = 0$ and $\theta_0=0$]. (ii) For the very narrow channel, for $\theta_c \rightarrow 0$; $K_n \rightarrow 0$ and $\sin(2\theta_c)/2\theta_c \rightarrow 1$. This produces, $\langle \Delta x^2\rangle = 2D_a t$.

Further Eq.~(\ref{p-msd2}) gives the MSD for a fixed $\theta_c$. However, the realistic situation is more complicated, as the transverse diffusion of the particle's center keeps $\theta_c $  changing. Therefore, to get the MSD and hence the diffusion constant for such a situation, we need to average Eqs~(\ref{p-msd2}) with the stationary distribution of $\theta_c$  or the particle center [see Eqs. (\ref{py}, \ref{p-theta-c})]. %It is difficult to get the MSD in a closed form from Eq.~(\ref{p-msd2}) with appropriate statistical averaging. 
To extract the diffusion constant, let's focus on the long-time limit, where MSD is simplified as,  
\begin{eqnarray}\label{p-msd3-long-time}
\langle \Delta x^2\rangle &=& 2D_{+} t + 2D_{-}I(a,b,\Delta) t
\end{eqnarray}
where, $$I(a,b,\Delta)=\int_{0}^{\theta_{max}}\left(\frac{\sin 2\theta_c}{2\theta_c}\right) \chi(\theta_c) d\theta_c. $$ This integral can be evaluated using distribution function~(\ref{p-theta-c}). For a rod like particle with $a\gg b$, $I(a,b,\Delta)$ can be expressed in a closed form,  
\begin{eqnarray}\label{p-msd3-long-appox}
I(a,b,\Delta)=\frac{1-\cos^3\theta_m}{3(\theta_{m}\sin\theta_m+cos\theta_m-1)}
\end{eqnarray}
Recall that $\theta_m = \arcsin(\Delta/2a)$. One can easily check that, as $\theta_m \rightarrow 0$, $I(a,b,\Delta) \rightarrow 1$. As expected, in this limiting situation, an elliptical disk diffuses with $MSD \approx 2D_a t$.

% In the inset of Fig.~6(a), we compare the variation of the diffusion constant (relative to free space diffusion) with the channel width for different aspect ratios, \( a/b \). Our analytical predictions based on Equation~(\ref{p-msd3-long-time}) align well with the simulation data. 

\subsubsection{Diffusion of Active Elliptical Particles in the Channel}
%Active particles have an extra degree of freedom: the direction of self-propulsion. %For the sake of simplicity, we assume the direction $\vec{v_0}$ is aligned with the major axis of the particle [see Fig.~1(d), prolate active disk]. 
If the particle is injected with $\vec{v_0}$ oriented along the channel axis, a directed motion is observed for $\Delta < 2a$ because the direction of self-propulsion of the particle cannot be reversed. To find mean displacement and average speed, we first consider the simplified situation where the particle centre is moving along the channel centre (y-coordinate fixed at zero). The component of self-propulsion along the channel axis is weighted by the distribution $p(\theta,t)$, 
\begin{eqnarray}\label{v-com-av}
v_0\langle\cos(\theta(t)+\phi) \rangle &=&v_0\sin\theta_c\cos\phi\left[\frac{1}{\theta_c} + \right. \nonumber\\ 
 && \left. 2\theta_c \sum_{n=1}^{\infty} \frac{(-1)^{n+1}\, e^{-D_\theta\left(\frac{n\pi}{\theta_c}\right)^2 t}}{n^2\pi^2 - \theta_c^2}\right]. \nonumber  
\end{eqnarray} 
This estimation assumes that rotational dynamics are not affected by self-propulsion. This assumption matches our simulation results as long as the transverse diffusion is completely frozen.  Using above expression in Eq.~(\ref{t-mean1})  one obtain, 
\begin{eqnarray}\label{t-mean2}
\langle \Delta x\rangle&=& \left[\frac{v_0\sin\theta_c\cos\phi}{\theta_c}\right] t \nonumber \\ 
&+& 2v_0\sin\theta_c \cos\phi \sum_{n=1}^{\infty} L_n \left[1-e^{-D_\theta\left(\frac{n\pi}{\theta_c}\right)^2 t}\right], 
\end{eqnarray}
where,
$$L_n=\frac{(-1)^{n+1}\theta_c^2}{D_\theta n^2\pi^2(n^2\pi^2 - \theta_c^2)}.$$  
As expected, in the long-time limit, mean square displacement becomes linear in time with average drift, defined as $\overline{v}=\lim_{t \to \infty}\Delta x/t$, 
\begin{eqnarray}\label{t-drift}
\overline{v}= v_0\sin\theta_c\cos\phi/\theta_c = \langle v_0 \cos(\theta+\phi) \rangle_{eq} t
\end{eqnarray}
Interestingly, the average drift is independent of the particle rotational diffusion. However, it is very sensitive to the channel width and directly proportional to self-propulsion strength. When channel width is not too large, $\overline{v}$ is a quadratic  function of $\theta_c$, $\overline{v}= v_0\cos\phi(1-\theta_c^2/6)$.  These features are well accord with the simulation results presented in Fig.7 (see lower inset).

%Note that Eq.~(\ref{t-mean2}) assumes $\langle sin\theta \rangle = 0$. This correspond to the situation symmetric initial angular distribution.  Where, all odd eigenmodes of the angular propagator disappear after averaging over the initial distribution. Futher, odd eigenmodes does not make any change in mean displacement in the longtime limit. It only contribute to transient properties. 

Note that Eq.~(\ref{t-mean2}) assumes $\langle \sin\theta \rangle = 0$, corresponding to a symmetric initial angular distribution. Under this condition, all odd eigenmodes of the angular propagator (\ref{full-propagator}) vanish upon averaging over the initial distribution. Furthermore, these odd eigenmodes do not affect the mean displacement in the long-time limit. They contribute only to transient properties. 

%Note that averaging taken with distribution (\ref{p_theta_c-fixed-st}) when particle's centre is restricted to move along the centre of the channel axis. However, the averaging should be taken over the distribution (\ref{p-theta-eq}) particle diffuses accross the channel. 

The mean square displacement of an active particle is a combination of thermal diffusion and correlated self-propelled motion, 
\begin{eqnarray}\label{t-mean-sq-3}
\langle \Delta x^2\rangle= 
\langle \Delta x^2\rangle_{th} +\langle \Delta x^2\rangle_{sp}  
\end{eqnarray}
Where $\langle \Delta x^2\rangle_{th}$ is the thermal contribution to the diffusion given by Eq.~(\ref{p-msd2}). The contribution from self-propulsion motion is obtained by making use of the autocorrelation (\ref{auto-cos_theta}) in Eq.~(\ref{t-msd1}) [see Appendix (\ref{A-diffusion-2}) for a detailed calculation],
  
%\begin{eqnarray}\label{t-mean-sq-sp-1}
%&& \langle \Delta x^2\rangle_{sp}  =\frac{ v_0^2 \cos^2\phi \sin^{2} \theta_c }{\theta_c^{2}} \, t^{2}  \nonumber 
%\\
%&+& v_0^2\cos^2\phi \sum_{n=1}^{\infty} M_n^2\left(\frac{t}{\lambda_n}-\frac{1-e^{-\lambda_nt}}{\lambda_n^2}\right) \nonumber
%\\
% &+& v_0^2\sin^2\phi \sum_{m=odd}^{\infty} N_m^2\left(\frac{t}{\tilde{\lambda}_m}-\frac{1-e^{-\tilde{\lambda}_mt}}{\tilde{\lambda}_m^2}\right)
%\end{eqnarray}

\begin{eqnarray}\label{t-mean-sq-sp-1}
\langle \Delta x^2\rangle_{sp} &=& \frac{v_0^2 t^2 \cos^2\phi \sin^{2} \theta_c }{\theta_c^{2}}   + 2v_0^2\cos^2\phi\sum_{n=1}^{\infty}A_n^2 \nonumber \\ &\times & \left(\frac{t}{\lambda_n} - \frac{1-e^{-\lambda_n t}}{\lambda_n^2}\right) + 2v_0^2\sin^2\phi\sum_{m\,=\text{odd}}B_m^2 \nonumber \\ &\times & \left(\frac{t}{\tilde{\lambda}_m} - \frac{1-e^{-\tilde{\lambda}_m t}}{\tilde{\lambda}_m^2}\right).
\end{eqnarray}
Where, $A_n$ and $B_m$, derived in Eq.~(\ref{A_n}) and Eq.~(\ref{B_m}), are given by,
\begin{eqnarray}
 %M_n &=& 4n^2 \pi^2 \sin^2\theta_c/(1-{\lambda}_n^2)^2 \nonumber \\
 A_n^2  &=& \frac{2 \sin^2 \theta_c}{\theta_c^2 \left(1 - \frac{n^2 \pi^2}{\theta_c^2}\right)^2}, \; {\rm for } \; n \geq 1 \\
 %N_m &=& m^2 \pi^2 \cos^2\theta_c/\theta_c^3(1-\tilde{\lambda}_m^2)^2
 B_m^2  &=& \frac{m^2 \pi^2 \cos^2 \theta_c}{\theta_c^3 \left(1 - \frac{m^2 \pi^2}{2\theta_c^2}\right)^2}, \; {\rm where } \; m =1,3,5 ... 
\end{eqnarray}
with,  eigenvalues of the even and odd modes $\lambda_n =D_\theta{n^2 \pi^2}/{\theta_c^2}$, and  $\tilde{\lambda}_m =D_\theta{n^2 \pi^2}/{2\theta_c^2}$, respectively .  As the contribution of eigenmodes is proportional to $1/n^4$, one can ignore the terms with $n,\; m >1$ in Eq.~(\ref{t-mean-sq-sp-1}). In the long-time limit, the exponential term disappears, and considering only the first odd and even modes, the self-propulsion contribution to mean-square displacement can be approximated as, 
\begin{eqnarray}\label{t-mean-sq-sp-long} \langle \Delta x^2\rangle_{sp} &\approx &  \frac{v_0^2  \cos^2\phi \sin^{2} \theta_c }{\theta_c^{2}}\; t^2  +   \frac{2v_0^2 \cos^2\phi A_1^2\theta_c^2}{D_\theta \pi^2} \; t  \nonumber \\ &+&  \frac{4v_0^2 \sin^2\phi B_1^2\theta_c^2}{D_\theta \pi^2} \; t %- 2v_0^2\left[\cos^2\phi\sum_{n=1}^{\infty}\frac{A_n^2}{\lambda_n^2} + \sin^2\phi\sum_{m\,\text{odd}}\frac{B_m^2}{\lambda_m^2}\right]
\end{eqnarray}
 %\begin{eqnarray} \label{t-mean-sq-sp-long}
%\langle \Delta x^2\rangle_{sp}  =\frac{4  v_0^2 \sin^{2} \theta_c}{D_\theta \pi^2 M_1^2} \, t+\frac{ v_0^2 \sin^{2} \theta_c}{\theta_c^{2}} \, t^{2} 
%\end{eqnarray}
When a particle diffuses with a constant drift, the mean-square displacement contains contributions from both diffusion and ballistic motion. The first term,  $\langle v \rangle ^2 t^2$,  on the right-hand side of the above equation, describes ballistic motion. The second term represents dispersion around the biased average trajectory.  Combining contributions from thermal and self-propulsion motion, we get the variance of the displacement  (spreading about the average trajectory) as 
 \begin{eqnarray} \label{t-spareding-long}
\langle \Delta x^2\rangle -\langle \Delta x\rangle^2 &=& \langle \Delta x^2\rangle_{\rm th}+\langle \Delta x^2\rangle_{\rm sp} -\langle \Delta x\rangle_{\rm th}^2  -\langle \Delta x\rangle_{\rm sp}^2\nonumber \\
&=& 2 D_{\rm eff} \, t  \nonumber
\end{eqnarray}
with,
\begin{eqnarray} \label{t-dif1}
D_{\rm eff} (\theta_c) = D_{+}  &+& D_{-}\frac{\sin 2\theta_c}{2\theta_c} + \frac{2v_0^2 \cos^2\phi A_1^2\theta_c^2}{D_\theta \pi^2}   \nonumber \\ &+&  \frac{4v_0^2 \sin^2\phi B_1^2\theta_c^2}{D_\theta \pi^2}  
\end{eqnarray}
The first two terms in the above equation are the thermal diffusion under restricted rotation. The third term accounts for the contribution from the even-dominating eigenmode. For a prolate active disk ($\phi = 0$), this term dominates over the others. The last term comes from the first odd eigenmode. It dominates for an oblate self-propelled particle ($\phi = \pi/2$). These estimates of effective diffusion have been compared with simulation results in Fig.~7. They corroborate fairly well.

If, at the start, prolate active particles are injected into the channel with self-propulsion orientation $\theta=0 $ or $\theta= \pi $. The self-propeller moves either in the positive or negative x-direction with equal probability. In this situation, the average displacement is zero; however, the mean-square displacement is given by Eq.~(\ref{t-mean-sq-sp-1}). Therefore, elliptical particles exhibit ballistic diffusion in the long-time limit,    
 \begin{eqnarray} \label{t2-spareding-long-mean-zero}
\langle \Delta x^2\rangle -\langle \Delta x\rangle^2 &=& \frac{ v_0^2 \cos^2\phi \sin^{2} \theta_c}{\theta_c^{2}} \, t^{2} 
+\mathcal{O}(t)  \nonumber \\
&\approx & v_0^2 \cos^2\phi \langle \cos\theta \rangle_{\rm eq}^2\, t^2
\end{eqnarray}
It is apparent that for a prolate active swimmer, quadratic dispersion is the most prominent feature. This interesting diffusion trait is absent in oblate active particles.  Equation (\ref{t2-spareding-long-mean-zero}) well accord with numerical simulation results (not shown).

The above expressions of diffusion of active particles assume the particle centre moves only along the channel centre ($y = 0$). When particles diffuse along the transverse directions,  the tilting angle $\theta_c$ becomes a function of the particle's distance from the wall. For such a diffusing particle-wall distance, one can approximate diffusion and drift by averaging over the appropriate distribution of particles' centres. Assuming very fast transverse equilibration, the average diffusion and drift can be estimated as, 
\begin{eqnarray} 
D &=& \int_{-y_{max}} ^{y_{max}} \rho_{st}(y) D_{\rm eff}(y) \; dy \label{t2-active-av}\\
v_{av} &=& \int_{-y_{max}} ^{y_{max}} \rho_{st}(y) \overline{v}(y) \; dy \label{t2-drif-av}
\end{eqnarray}

By using the distribution (\ref{py-theta-m1}-\ref{D_theta-large-t8}), we can determine the average diffusion. This result aligns with the trends observed in the numerical results for the diffusion constant [see Fig.~8(b)]. However, the apparent mismatches between simulation results and analytic estimates might arise from nontrivial self-propulsion-induced particle-wall interactions that require further attention. This could be addressed in further studies with more detailed modeling of particle-wall interactions. %Understanding this issue requires further studies with acute modeling about particle wall-interaction. 
%The possible reason of discrepancies,
%the assumption of instantaneous transverse equilibration leads to inconsistencies.  Practically, orientation and position of the center are correlated; thus, averaging with the quasi-static equilibrium approximation (\ref{t2-active-av}-\ref{t2-drif-av}) loses its validity.  %On the other hand, for the fast rotational diffusion limit ---  where particle orientation equilibrates much more rapidly --- the analytical estimates perform quite well. 

\begin{figure}[tp]
\centering \includegraphics[width=7cm]{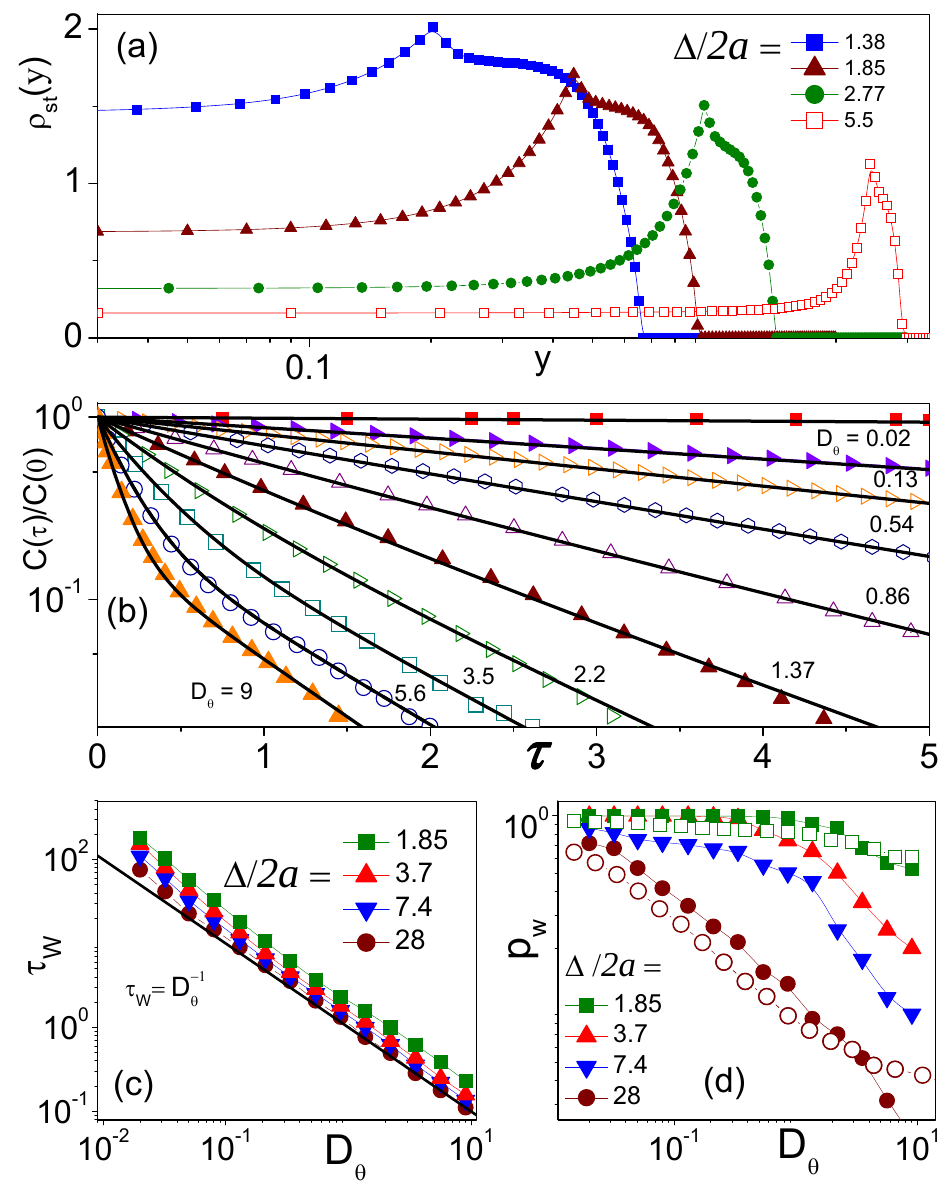}
%\centering \includegraphics[width=8cm]{Fig5b.pdf}
%\centering \includegraphics[width=8cm]{Fig1cde.pdf}
\caption{ (Color online)
Density distribution, autocorrelation function, relaxation time on State W ($\tau_w$), and its probability factor ($p_W$) for a prolate active particle when the channel width exceeds the particle's largest diameter. (a) Stationary distribution for different channel widths (see legends) and $l_\theta \gg \Delta$. (b) Normalized autocorrelation $C(\tau)/C(0)$ for different $D_\theta$ (see legends) and $\Delta = 4$.  $C(\tau)/C(0)$ are fitted with Eq.~(\ref{auto-co-limit-1}) to extract $\tau_w$ and $p_{W}$, based on least square fit. (c) $\tau_w$ versus $D_\theta$ for different channel widths. The solid line shows decay as $D_\theta^{-1}$.  (d) $p_W$ versus $D_\theta$ for different channel widths. Empty symbols are direct simulations of $p_w$ for $\Delta/2a = 1.85{\;\rm (squres) \;  and} \; 28 \; {\rm (circles)} $. The simulation parameters (unless otherwise specified in the legends) are \(a=0.54\), \(b=0.09\), \(D_{\theta}=0.1\), $v_0 = 1$, \(D_a=0.2\), $\phi = 0$ and \(D_b=(b/a)D_a\).  \label{F8}}
\end{figure}

\begin{figure}[tp]
\centering \includegraphics[width=7cm]{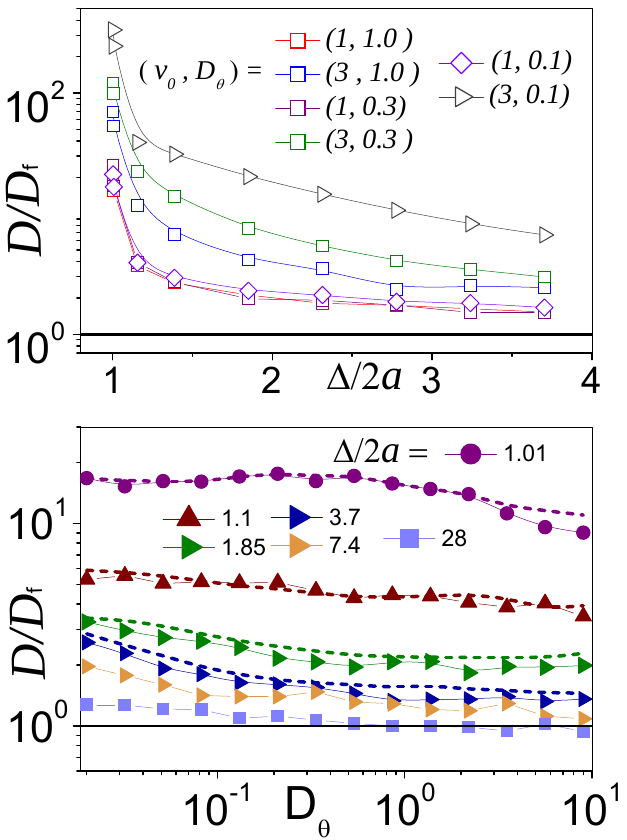}
%\centering \includegraphics[width=8cm]{Fig5b.pdf}
%\centering \includegraphics[width=8cm]{Fig1cde.pdf}
\caption{ (Color online)
(a) Effective diffusion $D$ (in units of free-space diffusion, $D_f = D_{+}+v_0^2/2D_\theta$) as a function of channel width (in units of the particle's largest diameter $2a$) for different self-propulsion parameters $v_0$ and $D_\theta$ (see legends). (b) $D/D_{f}$ as a function rotationl diffusion constant, $D_\theta$ for different channel widths (see legends).  The dotted lines are based on the simulation of the correlation time and $p_W$ and Eq.(\ref{total-diff-two-st-1}).  The simulation parameters (unless otherwise specified in the legends) are \(a=0.54\), \(b=0.09\), \(D_{\theta}=1\), $v_0 = 1$, \(D_a=0.2\), $\phi = 0$ and \(D_b=(b/a)D_a\).  \label{F10}}
\end{figure}

\subsection{Translational diffusion when the channel width is larger than the particle's diameter}
 %Figure 10(a) depicts the variation of the effective diffusion constant (in units of free-space diffusivity) as a function of channel width (in units of the particle's largest diameter) for different values of self-propulsion strength and bulk rotational diffusion constant. It is apparent from the simulation data that, when the channel width is slightly larger than the particle's major axis, diffusion of self-propelled particle's enhances 3 to 50 times depending upon the particle's geometry and rotational diffusion. Such an effect arises due to self-propulsion-induced particle-wall interaction. Self-propulsion pushes particles against the boundary wall; as a result, as long as the self-propulsion length is much shorter than the channel, particles are most likely to stay near the wall with a specific configuration [see Fig.~9(a)].   Such an effect causes a significant deviation in rotational diffusion compared to the free-space scenario. Simulation results presented in Fig.~9(b) show that rotational relaxation time, defined through the autocorrelation function, $\langle\cos\theta(\tau)\cos\theta(0)\rangle$, displays two distinct decay constants. The faster decay constant characterizes free-space rotational relaxation, while the slower mode reflects the influence of self-propulsion-induced particle-wall interactions. 

 Figure 10(a) shows the effective diffusion constant $D_{\rm eff}$ (in units of free-space diffusivity) as a function of channel width (in units of the particle's largest diameter) for different values of self-propulsion strength and bulk rotational diffusion constant. The simulation data indicate that when the channel width is slightly larger than the particle's major axis, the diffusion of self-propelled particles increases by 3 to 500 times, depending on particle geometry and rotational diffusion. This effect arises from self-propulsion-induced particle-wall interactions. Self-propulsion pushes particles against the boundary wall; as a result, as long as the self-propulsion length is much larger than the channel, particles are most likely to remain near the wall in a specific configuration [see Fig.~9(a)]. This behavior causes a significant deviation in rotational diffusion compared to the free-space scenario. In a different model of a rod-like particle involving chirality,  a similar wall-induced effect on one-dimensional diffusivity was observed by van Teeffelen {\it et. al}\cite{vanTeeffelen2008}.

Simulation results in Fig.~9(b) show that the rotational relaxation time, defined by the autocorrelation function $\langle\cos\theta(\tau)\cos\theta(0)\rangle$, displays two distinct decay constants. The faster decay characterizes free-space rotational relaxation, while the slower mode reflects self-propulsion-induced particle-wall interactions. These results suggest that in a confined structure, an active particle exists in two states: near the wall and far from the wall, with distinct dynamical properties. The two-state nature of active particles has also been noted in previous works~\cite{Speck2016,Lee2013}. 
 
To understand the diffusion mechanism of an active elliptical swimmer in a channel, we use a two-state Markov process in which the particle switches between two states~\cite{vanKampen2007,Gardiner2004}:
\begin{eqnarray} \label{diff-dichotomous}
%\rm {State \; B \rightleftharpoons State \; W} \nonumber 
\rm {State \; B \xrightleftharpoons[k_{wb}]{k_{bw}} State \; W} \nonumber 
\end{eqnarray}
State W, where the particle diffuses near the wall under geometric constraint; State B, where the particle diffuses unconstrained in the bulk. The transition rates $k_{bw}$ ($B \rightarrow W$) and $k_{wb}$ ($W \rightarrow B$) determine the stationary probabilities of finding the particle in the B and W states, $p_B = k_{bw}/(k_{bw}+k_{wb})$ and $p_W = k_{wb}/(k_{bw}+k_{wb})$. Additionally, states B and W have rotational diffusion constants, $D_\theta ^{b}$ and $D_\theta ^{w}$, respectively.  
To estimate the translational diffusion constant, we need the orientation-relaxation time of the particle.  State-resolved orientation correlation functions can be expressed as 
\begin{eqnarray} \label{auto-resolved}
C_W(t)&=&\langle \cos \theta(0)\cos\theta(t) \delta_{s(t),W}\rangle,   \\
 C_B(t)&=&\langle \cos \theta(0)\cos\theta(t) \delta_{s(t),B}\rangle.
\end{eqnarray}
The full normalized correlation is given by
\begin{eqnarray} \label{auto-total}
\psi(t) = [C_W(t) + C_B(t)]/[C_W(0) + C_B(0)],
%\rm {State \; B \xrightleftharpoons[k_{wb}]{k_{bw}} State \; W} \nonumber 
\end{eqnarray}
The straightforward calculation shows that $\psi(t)$ is a weighted sum of exponential decay terms that depends not only on rotational relaxation within each state but also on state-to-state switching. For details, we refer to Appendix~\ref{two-state-model}.  The general form of $\psi(t)$ appears as, 
\begin{eqnarray} \label{auto-tota2}
\psi(t) = \left( \frac{\lambda_{+}-\overline{D}_\theta}{\lambda_{-}-\lambda_{+}} \right) e^{-\lambda_{-}t}+\left(\frac{\overline{D}_\theta - \lambda_{-}}{\lambda_{+}-\lambda_{-}} \right) e^{-\lambda_{+}t},
%\rm {State \; B \xrightleftharpoons[k_{wb}]{k_{bw}} State \; W} \nonumber 
\end{eqnarray}
Where eigenvalues of the relaxation matrix, $\lambda_{\pm}$ and average rotational diffusion $\overline{D}_\theta$ are given by, 
\begin{eqnarray} \label{eigen-values}
\lambda_{\pm} &=& \frac{D_\theta ^w+ D_\theta ^b + k_{wb}+k_{bw}}{2} \nonumber \\  
&\pm &\frac{1}{2}\sqrt{(D_\theta ^w - D_\theta ^b + k_{wb}-k_{bw})^2+4k_{wb}k_{bw}} \nonumber \\
\end{eqnarray}
and, $\overline{D}_\theta = p_w D_\theta ^w + p_b D_\theta ^b$.  Using Green–Kubo relation, one can easily obtain the translational diffusion constant of the particle along the channel axis,
\begin{eqnarray}\label{2-st-D1}
D_{\rm eff}=D_{\rm p}+v_0^2 C_{t}(0) \int_0^\infty\psi(t)\,dt. 
\end{eqnarray}
The first term $D_{\rm p}$ is the thermal diffusion along the channel axis, while the second term estimates the self-propulsion contribution to diffusion.  Further, the normalization factor of the autocorrelation $C_{t}(0)=C_W(0) + C_B(0)= \langle \cos^2\theta \rangle$, represents the square of the projection of the self-propulsion direction along the channel axis. The evaluation of the integral in Eq.~(\ref{2-st-D1}) yields, 
\begin{eqnarray}\label{2-st-D2}
D_{\rm eff}=D_{\rm p}+
v_0^2 C_0(0)
\left[
\frac{\lambda_+-\overline D_\theta}
{\lambda_-(\lambda_--\lambda_+)}
+
\frac{\overline D_\theta-\lambda_-}
{\lambda_+(\lambda_+-\lambda_-)}
\right] \nonumber \\
\end{eqnarray}
The above expression for diffusion based on the two-state model assumes no approximations. However, finding the model parameters poses challenges. The parameters, $k_{wb},\; k_{bw}, \; {\rm and} \; D_{\theta}^w$, are easy to define, but difficult to obtain their values. Without information about the model parameters,  the above expression of diffusion is of no practical use. Through numerical simulation of $p_{b}, {\rm and}\; p_{w}$ one can obtain the ratio of transition rates, $k_{wb}/k_{bw}$. However, obtaining individual transition rates requires additional information, like, the average relaxation time of the state-switching process, $1/(k_{wb}+k_{bw})$.  
To better understand the relaxation dynamics and the diffusion phenomenon without knowing the exact values of $k_{wb}, \; {\rm and} \; k_{bw}$, we now consider the following limiting situation where we can simplify our analysis.  

%Escape from State W requires an elliptical active particle to undergo sufficient rotational reorientation against the direction of self-propulsion. Consequently, the residence time in State W is expected to become considerably longer than the corresponding restricted rotational relaxation time. Under such circumstances, one may assume a slow inter-state transition regime, with (k_{wb}, k_{bw} \ll 1), in which the particle has sufficient time to lose its initial orientational memory before switching between States B and W. However, identifying an appropriate range of self-propulsion parameters for which this approximation is reliably valid is challenging, since both the rotational relaxation times within the two states and the inter-state relaxation time are expected to exhibit similar dependences on (D_\theta) and (v_0). Nevertheless, we find that this approximation works reasonably well in the strong self-propulsion regime, providing an analytical rationale for the simulation results.
An elliptical active particle's escape from State W requires sufficient rotational reorientation against the self-propulsion force. Thus, it is expected that the residence time in State W can become much larger than its restricted rotational relaxation time.  Under such circumstances, one may assume a very slow internal relaxation, $k_{wb}, k_{bw} \ll 1$, such that the particle has sufficient time to lose its initial orientational memory before transition between states B and W. Nevertheless, identifying a suitable range of self-propulsion parameters for which this approximation is reliably valid is challenging, since both the rotational relaxation times within the two states and the inter-state relaxation time are expected to follow similar trends with variations of $D_\theta$ and $v_0$. However, we find that the assumption of slow internal relaxation works reasonably good when the self-propulsion strength is sufficiently large. Further, this simplified situation provides analytical reasoning to interpret the simulation results. To this end, we assume the limit $k_{wb}, k_{bw} \rightarrow 0 $, where the autocorrelation (\ref{auto-tota2}) reduces to a weighted sum of two independent relaxations, 
\begin{eqnarray} \label{auto-co-limit-1}
\psi(t) = p_B e^{-t/\tau_b} + p_W e^{-t/\tau_w} 
\end{eqnarray}
Where $\tau_b = 1/D_\theta^b$ and $\tau_w = 1/D_\theta^w$ are the rotational relaxation times of the particle in states B and W, respectively. The above expression of $\psi(t)$ implies that overall relaxation is a superposition of two different orientational memories with different timescales. 
Note that Eq.~(\ref{auto-co-limit-1}) further assumes effective single-exponential rotational relaxation within both states.     %Note that Eq.~(\ref{auto-co-limit-1}) assumes that the particle's orientation randomizes (decorrelates) independently of switching (i.e., changing state doesn't preserve rotational memory). 

As we mentioned earlier, numerical results show that the autocorrelation function displays two time constants, consistent with Eqs.~(\ref{auto-tota2},\ref{auto-co-limit-1}). The simplified autocorrelation~(\ref{auto-co-limit-1}), along with simulation results, allows us to estimate model parameters.  Least-squares fitting of two decaying tails of the autocorrelation function produces $\tau_b$, $\tau_{w}$, $p_{B}$ and $p_{W}$. As $\tau_b = 1/D_\theta$, and $p_B=1-p_W$, from the least-squares fit we extracted two unknown parameters $p_W$  and $\tau_{w}$. They depend on the channel width, $a/b$, $v_0$, and $D_\theta$. In Fig.~9(c) we depict the variation of $\tau_w$ as a function of $D_\theta$. For large rotational diffusion, when $l_\theta < \Delta$, $\tau_w$ grows insensitive to the channel width and, as expected, decays as $1/D_\theta$. However, for $l_\theta > \Delta$, $\tau_w$ decays faster than $D_\theta^{-1}$. 

\begin{figure}[tp]
\centering \includegraphics[width=8cm]{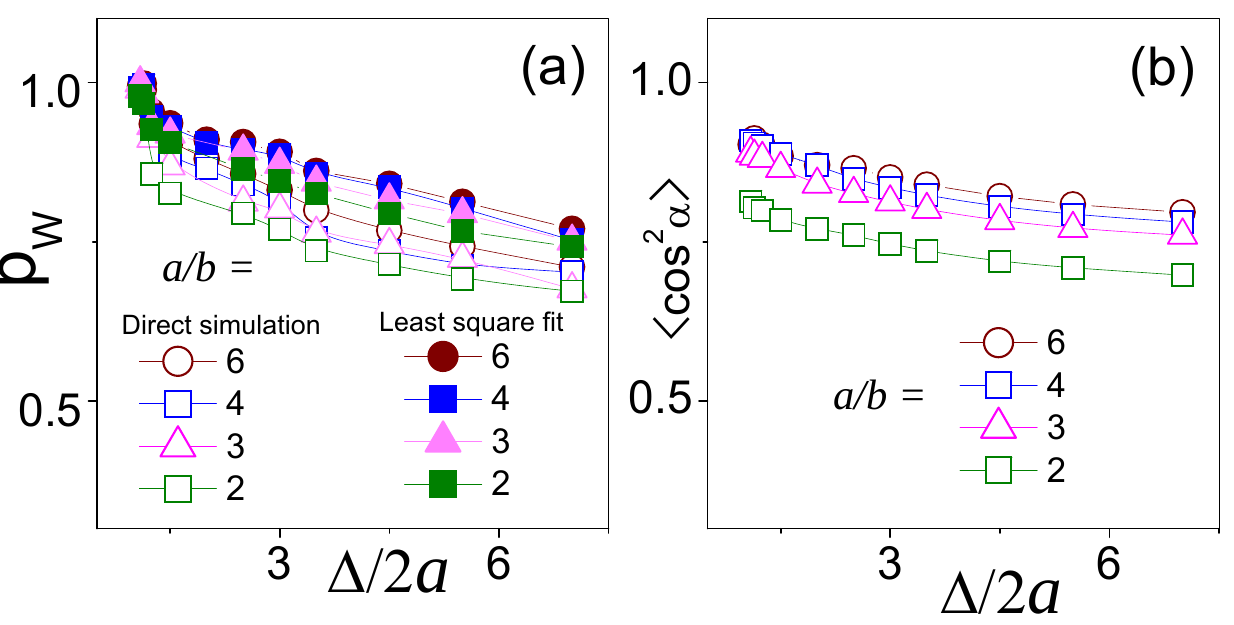}
\centering \includegraphics[width=8cm]{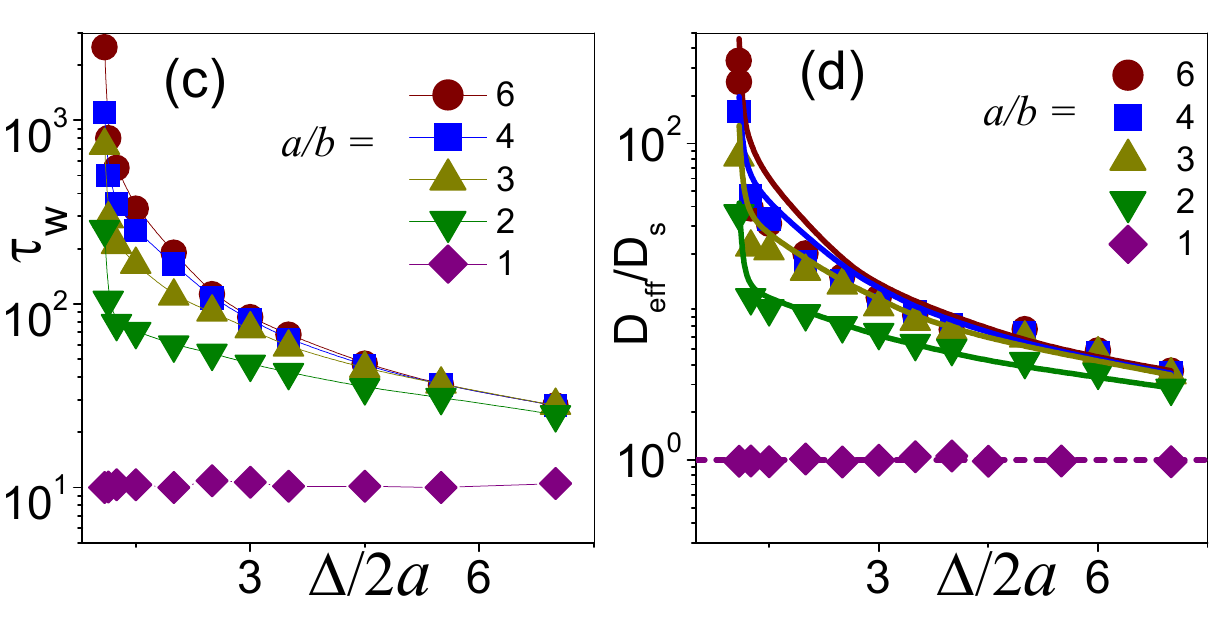}
%\centering \includegraphics[width=8cm]{Fig1cde.pdf}
\caption{ (Color online)
(a) Wall population, $p_w$, as a function of channel width for different aspect ratios, $a/b$. Solid symbols show simulation data from a least-squares fit to the autocorrelation (\ref{auto-co-limit-1}), while open symbols show direct simulations of $p_w$. (b) $\cos^2\alpha$, normalization factor of autocorrelation when particles stay at State W, versus channel width. (c) $\tau_w$ versus $\Delta/2a$ obtained from least-square fit. (d) Effective diffusion as a function of $\Delta/2a$. Solid symbols are direct simulation results, while solid lines represent estimates based on Eq.~(\ref{total-diff-two-st-1}).  The simulation parameters (unless otherwise specified in the legends) are:  \(a=0.54\), \(a/b= \) see legends,  \(D_{\theta}=0.1\), $\phi = 0$ and \(D_a=0.2\), $v_0 = 3$, \(D_b=(b/a)D_a\).   \label{F11}}
\end{figure}

Making use of the expression of the autocorrelation function  $\psi(t)$ [ Eq.~(\ref{auto-co-limit-1})], one can readily obtain an expression for the translational diffusion constant along the channel axis, 
\begin{eqnarray} \label{total-diff-two-st-1}
D_{\rm eff} = p_B D_{\rm bulk} + p_W D_{\rm wall}
\end{eqnarray}
The bulk diffusion constant is, $D_{\rm bulk} = D_{+}+v_0^2/2D_\theta$. Diffusion on the wall, $D_{\rm wall}$, largely depends on the particle's aspect ratio and channel width in addition to the self-propulsion properties. 

 For a narrow channel with $l_\theta \gg \Delta$, particles spend the overwhelming majority of their time sliding on the walls. While the particle slides on the wall, its velocity switches mainly between two velocity states, $\pm v_0\cos\alpha$, with time constant $\tau_{w}$.  Here, $\alpha$ is the sliding angle (direction of $\vec v_0$, with respect to the positive x-axis) when the particle moves along the top wall in the positive direction of the channel axis.  The four possible sliding angles are: $\pm \alpha$ and $\pi \pm \alpha$.  Thus, diffusion along the channel axis on the walls becomes a dichotomous process where the particle switches between two velocity states, $\pm v_0 \cos\alpha $, with time constant $\tau_{w}$. This approximation with averaging over orientation produces,  
\begin{eqnarray} \label{diff-dichotomous-1}
D_{\rm wall} = \langle D_{xx}(\alpha) \rangle + v_0^2 \langle\cos^2\alpha \rangle\; \tau_{w}
\end{eqnarray}
Where $D_{xx}(\alpha)$ is the thermal translational diffusion along the channel axis. Its value can be estimated from the diffusion tensor [see Eq.~(\ref{diff-tensor}) of Sec.II]. Note that one can arrive at this result directly using Eq.~(\ref{auto-co-limit-1}) and introducing the thermal contribution: $D_{\rm wall} \approx \langle D_{xx}(\alpha) \rangle + C_{t}(0)v_0^2\tau_w = \langle D_{xx}(\alpha) \rangle + v_0^2 \langle \cos^2\alpha \rangle \; \tau_{w}$.

Figures 9(d) and 11(a) display how the probability of finding the particle near the wall varies with the free-space rotational diffusion constant and the channel width, respectively. As expected, the simulation results illustrate that at very low diffusion constants, the particle prefers to stay in State W. However, $p_W$ starts falling sharply with increasing $D_\theta$ as soon as the channel width becomes larger than the free-space self-propulsion length. These figures also compare $p_w$ from a least-squares fit [to numerical data of autocorrelation with Eq.~(\ref{auto-co-limit-1})] with directly simulated wall population. For small channel width, they are in good agreement. However, for relatively large $\Delta$, least square fit overestimate $p_w$ about $5\%-15\%$. Moreover, for very large $D_\theta$ with $l_\theta \gg \Delta$, $\tau_w $ becomes of a magnitude similar to $ \tau_b$, as a result, the least squares fitting method does not work well to estimate $p_w$. However, this produces almost no impact on the estimation of $D_{\rm eff}$ as particles exhibit nearly the same diffusivity in both W and B states.   These little mismatches are also reflected in diffusion data when compared with Eqs.~(\ref{total-diff-two-st-1}-\ref{diff-dichotomous-1}) [see Fig.~10(b) and Fig.~11(d)]. 
%We numerically estimate $\alpha$ for a prolate active particle ($\phi = 0$), it produces $\cos^2\alpha \approx 0.47\pm 0.03$. 

Based on Eqs.~(\ref{total-diff-two-st-1}-\ref{diff-dichotomous-1}), the estimate of the diffusion constant is in good agreement with our direct simulation of $D_{\rm eff}$. In Fig.~10(b) we indicate results based on the Eqs.~(\ref{total-diff-two-st-1}-\ref{diff-dichotomous-1}) with a dashed line.  In Fig.~11(a-d) we represent the impact of aspect ratio $a/b$ on diffusion.  Figure 11(b) depicts the variation of the mean square projection of the self-propulsion direction along the channel axis when the particle stays at State W. As expected, it is almost insensitive to the channel width. It is apparent from Fig.~11(c-d) that both the rotational relaxation and diffusion are very sensitive to the particle shape and channel width. For spherical particles, rotational diffusion is the same as in the bulk; thus, their translational diffusion along the channel axis becomes $D_a+v_0^2/2D_\theta$, as reported in earlier studies~\cite{Yan2015,Peng2020}.

\begin{figure}[tp]
\centering \includegraphics[width=8cm]{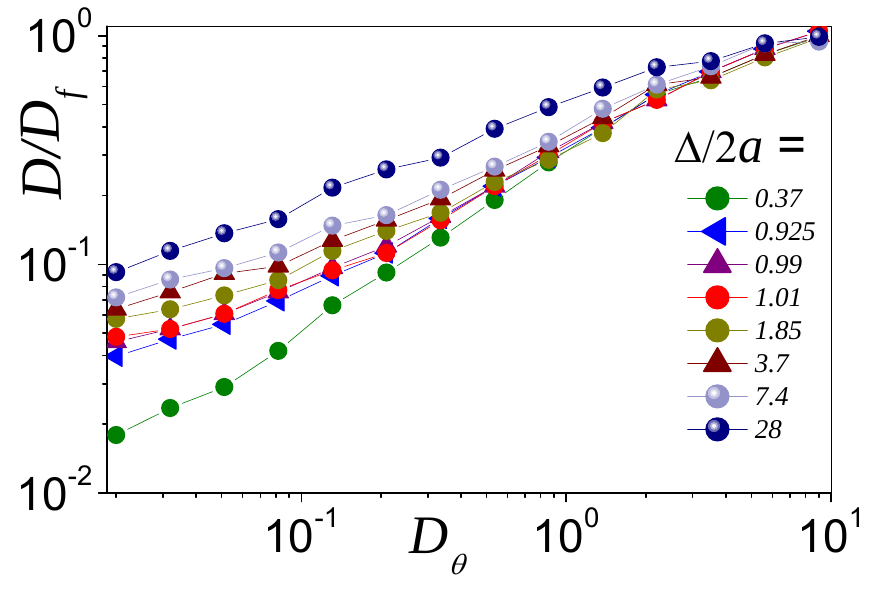}
%\centering \includegraphics[width=8cm]{Fig5b.pdf}
%\centering \includegraphics[width=8cm]{Fig1cde.pdf}
\caption{ (Color online)
 The effective diffusion constant as a function of rotational diffusion for an oblate active particle (the self-propulsion velocity direction is aligned with the particle's minor axis) for different channel widths (see legends). The simulation parameters (unless otherwise specified in the legends) are:  \(a=0.54\), \(b=0.09\), \(D_{\theta}=1\), \(D_a=0.2\), $v_0 = 1$, \(D_b=(b/a)D_a\), and $\phi=\pi/2$.  \label{F12}}
\end{figure}

For $l_\theta \gg \Delta$ one can further simplify the expression of autocorrelation~(\ref{auto-co-limit-1}) by ignoring the bulk contribution,   
\begin{eqnarray} \label{auto-co-limit-2}
\psi(t) \approx  e^{-t/\tau_w} 
\end{eqnarray}
Further, ignoring the contribution of thermal diffusivity, one obtains a simplified expression of effective translational diffusion. 
\begin{eqnarray} \label{diff-dichotomous-2}
D_{\rm eff} \approx v_0^2 \langle \cos^2\alpha \rangle \; \tau_{w}
\end{eqnarray}

The above two-state Markov model is valid for any arbitrary direction of self-propulsion velocity with respect to the particle's body frame. However, all the model parameters demonstrated in Figs. ~(9-11) are restricted to a prolate active disk, where self-propulsion is aligned with the particle's major axis.  We now consider the case of an oblate active disk where self-propulsion acts perpendicular to the particle's major axis ($\phi=\pi/2$). In Fig.~12, we demonstrate the variation of diffusion of an oblate active particle as a function of $D_\theta$ for different channel widths. Contrary to the case of a prolate disk, diffusion of an oblate particle is suppressed by almost ten to a hundred times depending upon the values of the accessible self-propulsion parameters and channel width. Oblate active particles preferably stay near the wall ($p_W \approx 1, \; {\rm and} \; p_B \approx 0 $) with self-propulsion direction perpendicular to the channel axis. For this type of self-propelled particle, the time constant $\tau_w$ is exceedingly high and exhibits very long diffusion transients.  However, the component of self-propulsion along the channel axis is vanishingly small. As a result, these oblate active particles show very low diffusivity for $\Delta \ll l_\theta$. In the opposite limit, $\Delta \gg l_\theta$, particle dynamics are dominated by bulk motion, and $D_{\rm eff}$ approaches its free-space value.   

Our simulation results show that prolate active swimmers exhibit the best diffusivity and are much more mobile than other directions of self-propulsion with respect to the particle's body frame. This is due to the fact that the prolate particle in State W, sliding with an optimal angle, facilitates spreading along the channel axis,  leading to improved transport efficiency.  This finding demonstrates that prolate active particles could be particularly advantageous in practical applications, such as targeted drug delivery systems, where precise navigation and dispersal are required within biological environments. By tailoring the shape and direction of self-propulsion, one may significantly enhance the efficacy of drug delivery methods.

\section{Summary and conclusions} 
We study Brownian motion of an elliptical particle in narrow channels with and without self-propulsion. Our study focuses on situations where the particle's largest diameter is either slightly larger or smaller than the channel width. We further consider various orientations of self-propulsion with respect to the particle's body frame. To characterize transport properties, we both numerically and analytically studied the stationary probability of the particle center and orientation, rotational relaxation, and drift and diffusion. Our main findings are summarized as follows:
\newline (i) The steady-state probability of finding an elliptical passive particle at a transverse position depends on its accessible orientation at that position. Restricted rotation reduces configurational entropy; thus, elliptical passive particles are more likely to stay where they are free to rotate. However, adding self-propulsion changes the scenario drastically; in addition to configurational degeneracy, particle-wall interactions determine both the position and orientation distributions of the particle in the channel. For an oblate active particle where the self-propulsion velocity is along the minor axis, the particle preferably stays near the wall with orientation parallel to the channel axis. Also, in prolate and intermediate cases, self-propulsion-induced wall accumulation dictates the equilibrium distribution.
\newline (ii) When the channel width is smaller than the particle's largest diameter,  due to restricted rotation, the particle remains aligned with the channel even after completely losing memory of its initial orientation.  For a fixed position of the particle centre, the autocorrelation function can be expressed in the general spectral form with rotational relaxation modes, $\tau_n = \theta_c^2/\pi^2 n^2 D_\theta$. In sufficiently long time, the slowest mode $\tau_1$ dominates and defines the relaxation time. For a moving centre of the particle, the relaxation time can be obtained through appropriate averaging. The presence of self-propulsion expedites rotational relaxation by pushing the particle closer to walls, where the amplitude of rotation gets more restricted. However, the scenario changes when the particle can completely rotate near the wall; it carries orientational memory for an exceedingly long time. 
 \newline (iii) For a channel width smaller than the major axis, restricted rotation enhances the diffusivity of an elliptical particle, as the particle preferably moves along the channel, with alignment having larger hydrodynamic mobility. Depending upon the initial condition, a self-propelled elliptical particle exhibits directional motion, super-diffusivity, and normal diffusion. 
 \newline (iv) When the channel width is slightly larger than the particle's largest diameter, active particles preferably stay near walls with a most probable orientation (determined by self-propulsion strength and intrinsic free-space rotational relaxation time). Rotational relaxation near the walls is much slower than in the bulk; as a result, an active elliptical swimmer exhibits a giant diffusivity with very long diffusion transients. To have a better understanding of the diffusion mechanism in this scenario, we adopted a two-state Markov model where the particle exists either on the wall or in the bulk. The two-state model corroborates our simulation results.

In conclusion, our study offers details of Brownian diffusion of an elliptical particle in a channel, which show how configuration degeneracy dictates the equilibrium distribution of the particle's centre and its orientation when self-propulsion is zero. However, self-propulsion-induced particle-wall interaction governs unbiased transport of an active elliptical disk in a channel as long as the channel width is comparable to or less than the persistent length.  Further, our study demonstrate prolate type active particles display much better diffusivity when the particle size is little less than the channel cross-section. These findings suggest a possible approach about how to design active swimmers to achieve best performance in emerging biomedical and nano-technological applications. Particularly to tailor particle size and aspect ratio, and to fabricate the desired active surface so that the required self-propulsion properties and their direction with respect to the particle body frame can be achieved. We expect our results will trigger further research activities to explore transport features in complex and more realistic scenarios. In particular, taking into account hydrodynamic interactions, chiral torque, bias, and inter-particle interactions. 
%%%%%%%%%%%%%%%%%%%%%%%%%%%%%%%%%%%%%%%%%%%%%%%%%%%%%%%%%%%%%%%%%%%%%%%%%

\section*{Acknowledgements}
 S.N. thanks CSIR EMR I New Delhi, India, for the award of a SRF-Direct Fellowship, file no.08/0155(23496)/2025-EMR-I. P.K.G. is supported by CSIR EMR II file no. 01/3115/23. P.B. thanks UGC,
New Delhi, India, for the award of a Junior Research Fellowship
\section*{Data Availability}
The data that support the findings of this study are available within the article.
\section*{Conflict of interest}
The authors have no conflicts to disclose.

\appendix

\section{Simplification of $p_{eq}(\theta)$ for $a \gg b$ and $\Delta > 2a$}\label{A} 
For a rod-like particle with $a \gg b$, $\theta_c \approx \arcsin[d(y)/a]$ the expression (\ref{py-gen}) can be approximated as, 
\begin{eqnarray}\label{py-gen-B1}
\rho_{\text{eq}}(y) \approx \tilde{N}_y  \left\{\arcsin\left[\frac{d(y)}{a}\right] \Theta(a-d(y)) + \frac{\pi}{2} \Theta(d(y)-a)\right\} \nonumber 
\end{eqnarray}
Probability of finding the particle within the distance $d$ from the wall, $p_1$ and beyond this region $p_2$ are given by,  
\begin{eqnarray}\label{py-gen-B2}
p_1 &=& 2 \tilde{N}_y  \int_0^a \arcsin\left(\frac{z}{a}\right) dz = 2 \tilde{N}_y a \left(\frac{\pi}{2}-1\right) 
\\
p_2&=& \frac{\tilde{N}_y \pi}{2}\int_{-\frac{\Delta}{2}+a}^{\frac{\Delta}{2}-a} dz  =\frac{\tilde{N}_y\pi}{2} \left(\Delta-2a\right) \nonumber 
\end{eqnarray}
Now, using the the normalization condition, $p_1+p_2=1$, one can eliminate $\tilde{N}_y$ from the expression (\ref{py-gen-B2}) to obtain,
\begin{eqnarray}\label{py-gen-B3}
p_1 &=&  \frac{2a(\pi-2)}{\pi \Delta  - 4a} 
\end{eqnarray}

\section{Stationary distribution for very slow rotational diffusion, $D_\theta \rightarrow 0$}\label{p-dis-low-D-th}

The stationary solution of Eq.~(\ref{Fokker-1}), for \(D_\theta \rightarrow 0\) is given by
\begin{eqnarray}
P_{st}(y,\theta)=
N_{st}(\theta)e^{\beta(\theta)y},
\end{eqnarray}
with
\begin{eqnarray}
\beta(\theta)=
\frac{v_0\sin(\theta+\phi)}{D_t(\theta)}.
\end{eqnarray}
For a given orientation, the particle center can explore the spatial interval \(-y_m(\theta) \leq y \leq y_m(\theta)\). The marginal probability,
\begin{eqnarray}
p(\theta)=\int_{-y_m(\theta)}^{y_m(\theta)}
P_{st}(y,\theta)\,dy.
\end{eqnarray}
Straightforward integration produces,
\begin{eqnarray}
p(\theta)=N_{st}(\theta)
\frac{2\sinh[\beta(\theta)y_m(\theta)]}
{\beta(\theta)}.
\end{eqnarray}
Therefore, the orientation-dependent normalization factor in Eq.~(\ref{py-theta-t})
\begin{eqnarray}
N_{st}(\theta)=
\frac{p(\theta)\beta(\theta)}
{2\sinh[\beta(\theta)y_m(\theta)]}.
\end{eqnarray}

The main concern here is how to find the angular marginal probability \(p(\theta)\). It is a conserved quantity for \(D_\theta = 0\), i.e., \(p(\theta,t)=p(\theta,0)\). One possibility for the initial distribution of the marginal probability distribution initial condition is the passive equilibrium distribution of Eq.~(\ref{p-theta-eq}). Making use of that equation, we obtained,
\begin{eqnarray}
N_{st}(\theta)=  \frac{N_0 y_m(\theta)\beta(\theta)}
{\sinh[\beta(\theta)y_m(\theta)]}.
\end{eqnarray}
It is easy to check that as \(v_0 \rightarrow 0\), \(\beta(\theta) \rightarrow 0\), and \(N_{st}(\theta) \rightarrow N_0\). The probability distribution functions converge to the passive particle case, with marginal probabilities given by Eq.~(\ref{py}) and Eq.~(\ref{p-theta-eq}).

%However, the above expression of $N_{st}(\theta)$ valid for $D_\theta = 0$, when particle orientation does not evolve. But the independent normalization for each orientation cannot be used when $D_\theta$ is very small but not exactly zero. In this situation we have two options: (i) the most accurate one is again the orientation-dependent normalization factor, which may be determined self-consistently from the full stationary equation. (ii) The second option is a constant normalization factor; it is not exact, but still produces results which are very close to simulation results.  

\section{Stationary distribution for very fast rotational diffusion}\label{p-dis-large-D-th}
 For $D_\theta \rightarrow \infty$, the dominating term in the Fokker-Planck equation (\ref{Fokker-1}) dictates the condition of stationarity, $D_\theta \partial^2P_{st}(y,\theta)/\partial \theta^2 =0$.  This produces a uniform orientation distribution within the allowed angular interval \( \theta \in \left[ -\theta_c(y), +\theta_c(y) \right] \), 
\begin{eqnarray}\label{D_theta-large-1}
P_{st}(y,\theta) = G(y) 
\end{eqnarray}
So, the distribution of the particle's centre can be expressed as $\rho(y)$ 
\begin{eqnarray}\label{D_theta-large-2}
\rho_{st}(y)=\int_{-\theta_c(y)}^{+\theta_c(y)} P_{st}(y,\theta) d\theta 
\end{eqnarray}
This produces,
\begin{eqnarray}\label{D_theta-large-3}
P_{st}(y,\theta) = \frac{\rho(y)}{2\theta_c(y)} 
\end{eqnarray}
Now averaging the translation drift and diffusion terms of the Fokker-Planck equation over fast angular variable, one dimensional stationary equation can be approximated as, 
\begin{eqnarray}\label{D_theta-large-4}
-\frac{\partial [\rho_{st} F_{av}(y)]}{\partial y} + \frac{\partial^2 [\rho_{st} D_{av}(y)]}{\partial y^2} = 0
\end{eqnarray}
Where, 
\begin{eqnarray}\label{D_theta-large-5}
F_{av}(y) &=& v_0\left\langle \sin(\theta+\phi)\right\rangle_\theta 
= \frac{v_0}{2\theta_c(y)} \int_{-\theta_c(y)}^{\theta_c(y)} \sin(\theta+\phi)\,d\theta \nonumber \\
 &=& 
 \frac{v_0 \sin\phi\,\sin\theta_c(y)}{\theta_c(y)}
\end{eqnarray}
and, 
\begin{eqnarray}\label{D_theta-large-6}
D_{\mathrm{av}}(y) =\frac{1}{2\theta_c(y)} \int_{-\theta_c(y)}^{\theta_c(y)}
D_t(\theta)\,d\theta.
\end{eqnarray}
Using Eq.~(\ref{py-gen-Dyy1}), we obtain, 
\begin{eqnarray}\label{D_theta-large-7}
D_{\mathrm{av}}(y) = D_{+}-\frac{D_{-}\sin2\theta_c(y)}{2\theta_c(y)}
\end{eqnarray}
The above straightforward one-dimensional coarse-grained form of Eq.~(\ref{D_theta-large-4}) completely ignores the configuration entropy factor that arises from accessible orientations at a given position of the particle centre. This leads to an inconsistent outcome. Particularly, for $\phi =0$, the average drift is zero. The distribution $\rho_{st}$ is expected to converge to the equilibrium distribution, $\rho_{st}(y) = \rho_{eq}(y) = A \theta_c(y)$. However, Eq.~(\ref{D_theta-large-4}) is not consistent with this expectation. The stationary state with incorporating configurational degeneracy factor, $d(y)=2\theta_c(y)$, one-dimensional coarse-grained equation assumed the Fick–Jacobs-type form,
\begin{eqnarray}\label{D_theta-large-4b}
-\frac{\partial [\rho_{st}(x) F_{av}(y)]}{\partial y} + \frac{\partial}{\partial y} D_{av}(y) d(y)\frac{\partial}{\partial y}\left[\frac{\rho_{st}(x)}{d(x)}\right] = 0 \nonumber \\
\end{eqnarray}
The zero flux solution of the  Eq.~(\ref{D_theta-large-4b}) is given by,
\begin{eqnarray}\label{D_theta-large-8}
\rho_{st}(y)= A \,\theta_c(y)
\exp\left[\int^y\frac{F_{\mathrm{av}}(y')}{D_{\mathrm{av}}(y')}\,dy'\right]
\end{eqnarray}
where, the constant \(A\) can be estimated by the normalization condition.

The average orientation distribution averaging over the distribution of the particle's position, is given by,
\begin{eqnarray}\label{D_theta-large-9}
&& p_{st}(\theta) = \int P_{st}(y,\theta) dy = \int \frac{\rho_{st}(y)}{2\theta_c(y)} dy \\
 &=& \frac{A}{2} \int_{\theta_c(y)\geq |\theta|}
\frac{1}{\theta_c(y)D_{\mathrm{av}}(y)}
\exp\left[\int^y \frac{F_{\mathrm{av}}(y')} {D_{\mathrm{av}}(y')} \,dy' \right]dy \nonumber 
\end{eqnarray}

\section{Auto-correlation function $\langle \cos\theta(\tau)\cos\theta(0) \rangle$}\label{Auto-cos}
%\end{eqnarray}
In the channel, for a fixed distance of the particle's center from the wall,  its orientation (stochastic variable) $\theta(t)$ reaches the stationary state with a uniform equilibrium distribution (\ref{p_theta_c-fixed-st}). The stationarity of $\theta(t)$, assures that autocorrelation is function of time difference $\tau = |t - t'|$:
\begin{eqnarray}
C_{\rm cos}(\tau) = \langle \cos\theta(t) \cos\theta(t') \rangle = \langle \cos\theta(\tau) \cos\theta(0) \rangle.
\end{eqnarray}
%Lets try to derive $C(\tau)$ using spectral decomposition of the Fokker-Planck operator.
For a stationary process, we can express the autocorrelation as,
\begin{eqnarray}\label{corelation-defination-1}
C_{\rm cos}(\tau) =&& \int_{-\theta_c}^{\theta_c}d\theta_0 \int_{-\theta_c}^{\theta_c} d\theta_1  \cos(\theta_1) \cos(\theta_0)  p_{\text{eq}}(\theta_0) \nonumber \\
 & &  \;\;\;\;\;\;\;\;\;\;\;\;\;\;\;\;\;\;\;\;\;\;\;  \times \;\;\; p(\theta_1, \tau \mid \theta_0, 0),  
\end{eqnarray}
where $p(\theta_1, \tau \mid \theta_0, 0)$ is the transition probability density satisfies Eq.~(\ref{R-diffusion-eqn}) with no flux boundary~(\ref{boundary_cond1}) and initial condition: $p(\theta_1, 0 \mid \theta_0, 0) = \delta(\theta_1 - \theta_0)$. The operator $ D_\theta \frac{\partial^2 }{\partial \theta_1^2}$ is Hermitian with respect to the Neumann boundary condition.
It form a complete set of orthonormal basis $\{ \phi_n \}$ [with respect to weighted inner product by $p_{eq}(\theta)$] and with a real, non-positive spectrum of eigenvalues $\{ \lambda_n \}$. The corresponding spectral decomposition of the transition probability produces, 
\begin{eqnarray}\label{p-transition-2}
p(\theta_1, \tau \mid \theta_0, 0) = p_{\text{eq}}(\theta_1) \sum_{n=0}^{\infty} e^{-\lambda_n \tau} \phi_n(\theta_1) \phi_n(\theta_0).
\end{eqnarray}
For zero mode ($n=0$) $\phi_0 = 1 $ and  $\lambda_0 = 0 $, other modes ($n \geq 1$) are with eigenfunctions $\phi_n (\theta)= \sqrt{2}\cos(n\pi\theta/\theta_c) $ and eigenvalues $\lambda_n = D_\theta (n\pi/\theta_c)^2 $. Now making use of Eq.(\ref{p-transition-2}) in Eq.~(\ref{corelation-defination-1}), we obtain, 
\begin{eqnarray}\label{corelation-defination-2}
C_{\rm cos}(\tau) = \sum_{n=0}^{\infty} A_n^2 e^{-\lambda_n^2 \tau}  ,
\end{eqnarray}
where, $A_n$ is cosine projection of $\phi_n$  weighted by $p_{eq}(\theta)$,
\begin{eqnarray}
A_n=   \int_{-\theta_c}^{\theta_c} \cos(\theta) \phi_n(\theta)  p_{\text{eq}}(\theta)  d\theta 
\end{eqnarray}
The above expression produces,
\begin{eqnarray} \label{A_n}
  A_0^2 = \frac{\sin^2 \theta_c}{\theta_c^2} \;{\rm and}\; A_n^2  = \frac{2 \sin^2 \theta_c}{\theta_c^2 \left(1 - \frac{n^2 \pi^2}{\theta_c^2}\right)^2}, \; {\rm for } \; n \geq 1
\end{eqnarray}
Finally, using this expression of $A_n$ in Eq.~({corelation-defination-2}) we obtain equation Eq.~(\ref{auto-cos_theta}) for a given $\theta_c$. Recall  that $\theta_c <\pi/2$. 

\section{Autocorrelation function $\langle \cos(\theta(t)+\phi)\cos(\theta(0)+\phi) \rangle$} \label{diffusion-1}
On expanding the total auto-correlation function,  $C_{t}(\tau) =\langle \cos(\theta(\tau)+\phi)\cos(\theta(0)+\phi) \rangle$, we obtain,
\begin{eqnarray} \label{A-diffusion-1}
C_{t}(\tau) &=& \cos^2\phi \; \langle \cos\theta(\tau)\cos\theta(0)\rangle  \nonumber \\
&& + \sin^2\phi \; \langle \sin\theta(\tau)\sin\theta(0)\rangle.
\end{eqnarray}
 Note that the mixed correlations in  $C_{t}(\tau)$ are zero due to symmetry in the distribution, $p(\theta,\tau) = p(-\theta,\tau)$, and hence in the associated propagator. Thus, 
\begin{eqnarray} \label{A-diffusion-2}
 \langle \sin\theta(\tau)\cos\theta(0)\rangle 
 = \langle \cos\theta(\tau)\sin\theta(0)\rangle = 0
\end{eqnarray}
Lets denote two components of $C_{t}(\tau)$ as,  $ C_{\rm cos}(\tau) = \langle \cos\theta(t)\cos\theta(0)\rangle$ and $ C_{\rm sin}(\tau) = \langle \sin\theta(t)\sin\theta(0)\rangle$. In the case of free rotational diffusion,
\begin{eqnarray} \label{A-diffusion-3} 
C_{t}(\tau) = C_{\rm sin}(\tau) = C_{\rm cos}(\tau)
\end{eqnarray}
It has already been noted in Sec.~IIIA that free-space diffusion is independent of the direction of self-propulsion ($\phi$) with respect to the particle's body frame. However, for restricted rotation,  
\begin{eqnarray} \label{A-diffusion-3} 
 C_{\rm sin}(\tau) \neq C_{\rm cos}(\tau)
\end{eqnarray}
We have already derived an expression for $C_{\rm cos}(\tau)$ in Appendix~\ref{Auto-cos}. Following the same method, one can derive an expression for $C_{\rm sin}(\tau)$. However, for the calculation of $C_{\rm sin}(\tau)$, one needs to take into account the odd modes as well in the conditional angular propagator. Note that in Eq.~(\ref{dis-final-free-theta}), odd parts contribute zero due to initial conditions. The complete propagator including odd modes is given by,
\begin{eqnarray}\label{full-propagator}
&& p( \theta_1, \tau \mid \theta_0, 0)  = p_{\text{eq}}(\theta_1) \sum_{n=0}^{\infty} e^{-\lambda_n \tau} \phi_n(\theta_1) \phi_n(\theta_0) \nonumber  \\ &+&p_{\text{eq}}(\theta_1) \sum_{m=odd}^{\infty} e^{-\tilde{\lambda}_m \tau} \psi_m(\theta_1) \psi_m(\theta_0)
\end{eqnarray}
Note that the first term of the above propagator is the contribution of even modes and is the same as Eq.~(\ref{p-transition-2}). The second term carry odd eigen modes, $\psi_m (\theta)= \sqrt{2}\sin(m\pi\theta/2\theta_c)$, and eigenvalues, $\tilde{\lambda}_m = m^2\pi^2 D_\theta/2\theta_c$ with odd integer values of $m$.  The auto-correlation function $C_{\rm sin}(\tau)$ is given by, 
\begin{eqnarray}\label{sin-correation-1}
C_{\rm sin}(\tau) = \int_{-\theta_c}^{\theta_c} d\theta_0 \int_{-\theta_c}^{\theta_c} d\theta_1 p( \theta_1, \tau \mid \theta_0, 0)\sin\theta_1 \sin\theta_0 \nonumber
\end{eqnarray}
As the even modes' contribution in the above integral will be zero, the above integral assumes the following simplified form, 
\begin{eqnarray}\label{sin-correation-2}
C_{\rm sin}(\tau) =\sum_{\rm m=odd} B_m^2 e^{-\tilde{\lambda}_m \tau} 
\end{eqnarray} 
with,
\begin{eqnarray}
B_m &=&\int_{-\theta_c}^{\theta_c} \sin(\theta) \psi_m(\theta)  p_{\text{eq}}(\theta)  d\theta \nonumber \\ 
&=& \frac{1}{\sqrt{2}\theta_c}\int_{-\theta_c}^{\theta_c} \sin\theta \sin\left(\frac{m\pi\theta}{2\theta_c}\right)  d\theta
\end{eqnarray}
Carrying out the above integration, we get,
\begin{eqnarray}\label{B_m}
B_m^2  = \frac{m^2 \pi^2 \cos^2 \theta_c}{\theta_c^3 \left(1 - \frac{m^2 \pi^2}{2\theta_c^2}\right)^2}, \; {\rm where } \; m =1,3,5 ... 
\end{eqnarray}

\section{Estimation of mean square displacement of an active particle} \label{diffusion-2}
\begin{eqnarray}\label{A-mean-sq-1}
%\langle \Delta x\rangle&=& v_0\int_0^t dt_1\langle \cos\Delta\theta(t_1)\rangle % \nonumber \\
\langle \Delta x^2\rangle_{sp} &=& v_0^2\int_0^t dt_1 \int_0^t dt_2 \langle \cos\Delta\theta(t_1)\cos\Delta\theta(t_2)\rangle  \nonumber 
\\
\end{eqnarray}
Recall that, $\Delta\theta(t) =  \phi +\theta(t)$ for the initial alignment $\theta_0 = 0$. The above integral  can be expressed as, 
\begin{eqnarray}\label{sq-tri}
\langle \Delta x^2\rangle_{sp} =v_0^2 \int_0^t dt_1 \int_0^t dt_2 \, C_t(|t_1 - t_2|),
\end{eqnarray}
Where, 
\begin{eqnarray}
 C_t(\tau)&=& \cos^2\phi \,C_{\rm cos}(\tau)+\sin^2\phi \,C_{\rm sin}(\tau)
\end{eqnarray}
with, $\tau = |t_1 - t_2|$. Using Eq.~(\ref{corelation-defination-2}) and (\ref{sin-correation-2}), the auto-correlation function with restricted rotation is given by,
\begin{eqnarray}\label{cas-auto-tau1}
 C_t(\tau) &=& \cos^2\phi A_0^2  + \cos^2\phi \sum_{n=1}^{\infty} A_n^2 e^{-\lambda_n \tau} \nonumber \\
 &+&\sin^2\phi\sum_{\rm m=odd} B_m^2 e^{-\lambda_m \tau}
\end{eqnarray}
Now converting the square domain integral in Eq.~(\ref{sq-tri}) to a triangular integral,  
\begin{eqnarray}
\langle \Delta x^2\rangle_{sp} = && 2v_0^2 \int_0^t d\tau \, (t - \tau) C_t(\tau).
\end{eqnarray}
We now plug in $C_t(\tau)$ into the above equation, and find the integral to obtain the following form of mean square displacement from the self-propulsion contribution,
\begin{eqnarray}
\langle \Delta x^2\rangle_{sp} &=& v_0^2 t^2 \cos^2\phi\,A_0^2 + 2v_0^2\cos^2\phi\sum_{n=1}^{\infty}A_n^2 \nonumber \\ &\times & \left(\frac{t}{\lambda_n} - \frac{1-e^{-\lambda_n t}}{\lambda_n^2}\right) + 2v_0^2\sin^2\phi\sum_{m\,=\text{odd}}B_m^2 \nonumber \\ &\times & \left(\frac{t}{\tilde{\lambda}_m} - \frac{1-e^{-\tilde{\lambda}_m t}}{\tilde{\lambda}_m^2}\right)
\end{eqnarray}
Making use of the values of $A_n$ and $B_n$, the $\langle \Delta x^2\rangle_{sp}$, the mean square displacement given by Eq.(\ref{t-mean-sq-sp-1}).
In the long time limit, the exponential terms vanishes the mean square displacement can be simplified as, 
\begin{eqnarray} \langle \Delta x^2\rangle_{sp} &\approx &  v_0^2 t^2 \cos^2\phi\,A_0^2 + 2v_0^2 t\left[\cos^2\phi\sum_{n=1}^{\infty}\frac{A_n^2}{\lambda_n} \right. \nonumber \\ &+& \left. \sin^2\phi\sum_{m\,\text{odd}}\frac{B_m^2}{\tilde{\lambda}_m}\right] %- 2v_0^2\left[\cos^2\phi\sum_{n=1}^{\infty}\frac{A_n^2}{\lambda_n^2} + \sin^2\phi\sum_{m\,\text{odd}}\frac{B_m^2}{\lambda_m^2}\right]
\end{eqnarray}

\section{relaxation matrix and eigenvalues} \label{two-state-model}
Over a small time interval $dt$, the orientational correlation decays in the wall state; $C_W(t)$ decays at rate $D_\theta^w$, particles leave the wall at a rate $k_{wb}$, and particles enter the state W from the state B with the rate $k_{bw}$. Thus,  the time evolution equation for $C_W(t)$ can be expressed as, 
\begin{eqnarray} \label{master1}
\frac{dC_W}{dt} &=& - D_\theta^w C_W - k_{wb} C_W + k_{bw} C_B \nonumber \\  
\end{eqnarray}
One can similar time-varying equation for $C_B(t)$. Thus, a two-state Markov model can be expressed as, 
\begin{eqnarray} \label{master2}
\frac{d}{dt} \begin{pmatrix} C_W \\ C_B \end{pmatrix} =  -\begin{pmatrix} D_\theta^w+k_{wb} & -k_{bw} \\ -k_{wb} & D_\theta^b+k_{bw} \end{pmatrix} \begin{pmatrix} C_W \\ C_B \end{pmatrix} 
\end{eqnarray}
The eigenvalues ($\lambda_{\pm}$) of the relaxation matrix,
$$ \begin{pmatrix} D_\theta^w+k_{wb} & -k_{bw} \\ -k_{wb} & D_\theta^b+k_{bw} \end{pmatrix} $$
is given by Eq.~(\ref{eigen-values}). The orientational correlation function $\psi(t)$ can be expressed as a sum of two exponentially decaying modes, 
\begin{eqnarray} \label{master3}
\psi(t)=N_{+} e^{-\lambda_{+}t} + N_{-} e^{-\lambda_{-}t}
\end{eqnarray}
The constants, $N_{+}$ and  $N_{-}$, can be determined using the following boundary conditions, 
\begin{eqnarray} \label{master4}
N_{+}  + N_{-} = \psi(0) = 1
\end{eqnarray}
and the initial decay rate, 
\begin{eqnarray} \label{master5}
-\dot{\psi(0)} = N_{+} \lambda_{+}  + N_{-} \lambda_{-}
\end{eqnarray}
As the switching terms cancel at $t = 0$,  initial decay rate of correlation can further be expressed as, 
\begin{eqnarray} \label{master6}
-\dot{\psi(0)} = p_{B} D_\theta^b + p_{W} D_\theta^w = \overline{D}_\theta
\end{eqnarray}
From Eqs.(\ref{master4}-\ref{master6}) one can express $N_{+}$ and  $ N_{-}$ in terms of the model parameters,
\begin{eqnarray} \label{master7}
N_{-} = \frac{\lambda_{+}-\overline{D}_\theta}{\lambda_{+}-\lambda_{-}}, \; {\rm and } \; N_{+} = \frac{\overline{D}_\theta - \lambda_{-}}{\lambda_{+}-\lambda_{-}}.
\end{eqnarray}
\section*{references}
\bibliography{ref}

\end{document}

\appendix 
\newline (i) {\it Very fast internal relaxation, $k_{wb}, k_{bw} \gg D_{\theta}^w,D_\theta^b$}: Lets introduce short hand notations are, $\Delta k = k_{wb}-k_{bw}$, $\Delta D_\theta = D_{\theta}^w-D_{\theta}^b$ and $k_t = k_{wb}+k_{bw}$ to for our analysis. The square root part of the eigenvalue $\lambda_{\pm}$ in Eq.~(\ref{eigen-values}) can be simplified as, 
\begin{eqnarray}
&& \sqrt{
(D_\theta^w-D_\theta^b+k_{wb}-k_{bw})^2
+4k_{wb}k_{bw}
} \nonumber \\ &=& \sqrt{
\Delta D_\theta^2+k_t^2-2\Delta D_\theta \Delta k
} 
\nonumber \\
&=& k_t\sqrt{
1+\frac{2\Delta k\Delta D}{k_t^2}
+\frac{\Delta D_\theta^2}{k_t^2}}
\nonumber \\
&\approx&
k_t+\frac{\Delta k\Delta D}{k_t}
\end{eqnarray}
 The last step involves Taylor series expansion taking into account leading order term in $\Delta D_\theta$. Substituting the above expression in $\lambda_{-}$ we obatin, 

\begin{eqnarray}
\lambda_-&\approx&
\frac{k_t+D_\theta^b+D_\theta^w}{2}
-\frac{1}{2}
\left(k_t+\frac{\Delta k\Delta D_\theta}{k_t}\right) \nonumber \\
&\simeq & \frac{1}{2}
\left[
D_\theta^b+D_\theta^w
-\frac{(k_{wb}-k_{bw})(D_\theta^w-D_\theta^b)}{k_{wb}+k_{bw}}
\right]
\nonumber \\
&\simeq & D_\theta^b \frac{k_{bw}}{k_{bw}+k_{wb}}+D_\theta^w \frac{k_{wb}}{k_{bw}+k_{wb}}
\end{eqnarray}

\end{document}